\documentclass[aps,prd,preprint,groupedaddress]{revtex4-2}

\usepackage{shuffle}
\usepackage{graphicx}
\usepackage{url}
\usepackage{xcolor}
\usepackage[textsize=tiny]{todonotes}
\usepackage{here}
\usepackage{slashed}
\usepackage{booktabs,array}
\usepackage{hyperref}
\hypersetup{colorlinks,citecolor=blue,linkcolor=blue,urlcolor=blue}

\newcommand{\dlog}{\textrm{d}\log}

\newcommand{\ep}{\epsilon}

\newcommand{\gram}[1]{\Delta_3^{(#1)}}

\newcommand{\vij}[1]{v_{#1}}

\newcommand{\cayley}[1]{\mathcal{C}_{#1}}
\newcommand{\kira}{\textsc{Kira}}
\newcommand{\fire}{\textsc{FIRE}}
\newcommand{\litered}{\textsc{LiteRed}}
\newcommand{\amflow}{\textsc{AMFlow}}
\newcommand{\diffexp}{\textsc{DiffExp}}

\newcommand{\mathematica}{\textsc{Mathematica}}

\newcommand{\ttX}{t\bar{t}X}
\newcommand{\ttZ}{t\bar{t}Z}
\newcommand{\ttH}{t\bar{t}H}
\newcommand{\ttW}{t\bar{t}W}

\newcommand{\Tone}{T_{p}}
\newcommand{\Ttwo}{T_{np}}

\newcommand{\figsize}{1.55}

\usepackage{amsmath}
\usepackage{amssymb}
\usepackage{tikz}

\usetikzlibrary{calc}
\usetikzlibrary{intersections}
\tikzset{boson/.style={color=blue, densely dashed, thick}}
\tikzset{top/.style={double, color=red, thick}}

\newlength{\diagwidth}
\newlength{\eqwidth}
\newcommand{\masterintegral}[3]{%
  \vspace{0.8em}%
  \noindent{\large\textbf{Sector: #1}}\par\nopagebreak\vspace{0.4em}%
  \begin{center}
    \begin{minipage}[c]{\diagwidth}
      \centering
      #2
    \end{minipage}%
    \hspace{1cm}
    \begin{minipage}[c]{0.52\textwidth}
      \centering
      \setlength{\abovedisplayskip}{0pt}%
      \setlength{\belowdisplayskip}{0pt}%
      \setlength{\abovedisplayshortskip}{0pt}%
      \setlength{\belowdisplayshortskip}{0pt}%
      \renewenvironment{align}{\begin{equation}\begin{aligned}}{\end{aligned}\end{equation}}%
      \renewenvironment{align*}{\begin{equation}\begin{aligned}}{\end{aligned}\end{equation}}%
      #3
    \end{minipage}%
  \end{center}%
  \vspace{0.8em}%
}

\newcommand{\masterintegralwide}[3]{%
  \vspace{0.8em}%
  \noindent{\large\textbf{Sector: #1}}\par\nopagebreak\vspace{0.4em}%
  \noindent\begin{minipage}{\textwidth}
    \begin{center}%
      \begin{minipage}[c]{\diagwidth}
        \centering
        #2
      \end{minipage}%
    \end{center}%
    \renewenvironment{align}{\begin{equation}\begin{aligned}}{\end{aligned}\end{equation}}%
    #3
  \end{minipage}%
  \vspace{0.8em}%
}

\allowdisplaybreaks

\begin{document}

\title{Analytic Properties of a Two-Loop Feynman Integral Family for
$t\bar{t}Z$ Production at Hadron Colliders}


\author{H.~Chawdhry}
\author{F.~Febres Cordero}
\author{L.~Reina}
\author{Y.~Tee}
\affiliation{Physics Department, Florida State University, Tallahassee,
Florida 32306-4350, USA}

\author{G.~Figueiredo,}
\affiliation{Institut de Physique Th\'{e}orique, CEA, CNRS, \\
Universit\'{e} Paris–Saclay, F–91191 Gif-sur-Yvette cedex, France}

\author{and M.~Kraus}
\affiliation{Departamento de F\'{i}sica Te\'{o}rica, Instituto de
F\'{i}sica, \\ Universidad Nacional Aut\'{o}noma de M\'{e}xico, Cd. de
M\'{e}xico C.P. 04510, M\'{e}xico}


\date{\today}

\begin{abstract}
We study the analytic properties of a planar family of two-loop
Feynman integrals arising in the calculation of QCD corrections to the top-antitop quark
pair production in association with a $Z$ boson at hadron colliders. The
integrals appear in the leading term of the color expansion of the
two-loop gluon-initiated scattering amplitudes containing a light-quark
loop. We construct a master-integral basis that renders the
differential equations fulfilled by the integrals in $\ep$-factorized form.
Furthermore, we present the analytic form of the differential
equations in terms of $\dlog$ forms and solve them numerically
employing high-precision boundary values produced through the
auxiliary mass method.
The numerical solutions are obtained both using generalized series
expansions and via a recently-introduced technique based on
Chebyshev polynomials.
Our work is a step forward towards a full
calculation of two-loop hard functions in the leading-color
approximation for $t\bar{t}Z$ production at the Large Hadron Collider.
\end{abstract}


\maketitle


\section{Introduction}
\label{sec:intro}
Top quarks are the heaviest known elementary particles. As such, they
play a special role both in stress-testing the quantum structure of
the Standard Model (SM) and in probing new physics beyond it. Testing the
top-quark couplings to electroweak gauge bosons ($W,Z,\gamma$) and the
Higgs boson ($H$) is particularly interesting since they
connect to some more enigmatic and at the same time less constrained areas of the SM. These couplings are
measured at the Large Hadron Collider (LHC) through top-quark pair
associated production ($t\bar{t}+X$, with $X=W,Z,\gamma,H$) and will
be determined with percent-level precision at the High-Luminosity LHC (HL-LHC)
(see e.g.~\cite{Schwienhorst:2022yqu,ATLAS:2025eii}).
Such level of experimental precision demands a comparable
control of theoretical uncertainties in related SM predictions, which
in many cases require up to next-to-next-to-leading order (NNLO)
corrections in the strong coupling constant~\cite{Huss:2025nlt}.

In this article we focus on $t\bar{t}Z$ production and study the
analytic properties of a gauge-invariant subset of two-loop amplitudes
for $gg\to\ttZ$ scattering which contributes to the two-loop QCD NNLO
virtual corrections for this process. More precisely, we compute
two-loop master integrals that appear in the leading term of the color
expansion for the $gg\to\ttZ$ amplitudes which contain a light-quark
closed loop. These integrals are particularly challenging as they
depend on seven kinematic variables and include massive
propagators. Great progress has been made during the last few years
studying this type of integrals, some of which also appear in
$\ttH$~\cite{FebresCordero:2023pww,Agarwal:2024jyq,Chen:2026bxb,Devoto:2026rkh} and
$\ttW$~\cite{Becchetti:2025qlu} production (see also studies computing
two-loop master integrals of top-antitop production in association
with a massless
object~\cite{Badger:2024fgb,Becchetti:2025oyb,Bera:2026qxx}).
Fixed-order NNLO QCD predictions for $\ttX$ production (with $X=H,W,j$, and
$\gamma$) have also been
presented~\cite{Catani:2022mfv,Buonocore:2023ljm,Balsach:2025jcw,Badger:2025ljy,Badger:2025ilt,Becchetti:2026awn,Becchetti:2026yxl}.

\begin{figure}[h]
\begin{center}
 \includegraphics[scale=0.6]{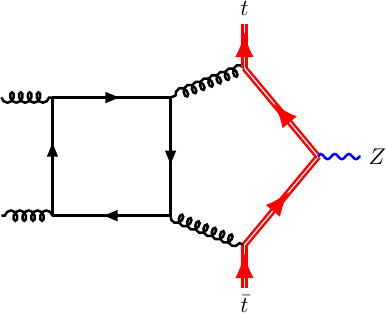}
 \hspace{5mm}
 \raisebox{-3mm}{\includegraphics[scale=0.6]{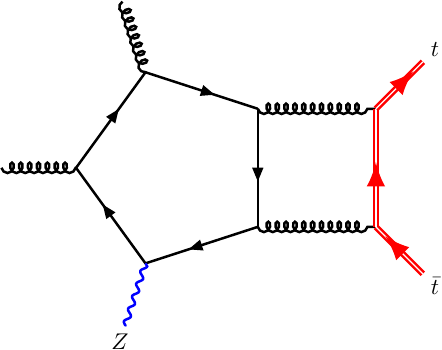}}
 \hspace{5mm}
 \raisebox{2mm}{\includegraphics[scale=0.6]{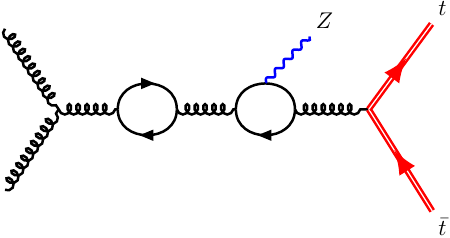}}
\end{center}
 \caption{Examples of two-loop Feynman diagrams contributing to the partial
   amplitude $\mathcal{A}^{(2)}_{gg\ttZ}$ (see text for more details).
   The red double lines represent top quarks and the external blue
   wavy line a Z boson. Light quarks are represented by black solid
   lines and gluons by black springy lines.}
 \label{fig:feyndiags}
\end{figure}

The leading term in the color decomposition of the $gg\to\ttZ$ $2$-loop
amplitude can be written as (see e.g.~\cite{Abreu:2021asb})
\begin{equation}
\mathcal{M}_{gg\ttZ}^{(2)} = \left(\frac{N_c}{2}\right)^2 \sum_{\sigma\in
S_2} \left(T^{a_{\sigma(4)}}T^{a_{\sigma(5)}}\right)_{i_1}^{\ \bar{\imath}_4}
\mathcal{A}_{gg\ttZ}^{(2)}(1_t,2_{\bar{t}},3_Z,\sigma(4)_g,\sigma(5)_g)\, ,
\end{equation}
where $T^a$ are the generators of $SU(N_c)$; $S_2$ is the symmetric
group of two elements (which in our notation are the indices $4$ and
$5$); $a_j, i_1$ and $\bar{\imath}_4$ represent the color indices of
the gluons ($j=4,5$), top, and antitop respectively, and
$\mathcal{A}_{gg\ttZ}^{(2)}(1_t,2_{\bar{t}},3_Z,4_g,5_g)$
is the corresponding $2$-loop partial
amplitude~\cite{Mangano:1988kk,Bern:1990ux}, with arguments the
momentum indices for the external particles. The partial amplitude
admits an expansion in the number of massless quark flavors $N_f$ and in the
corresponding electroweak vector ($v_i$) and axial-vector ($a_i$) couplings (the $i$
index labels the quark to which the $Z$ boson couples) such that
(omitting arguments of the amplitudes for simplicity):
\begin{equation}
\begin{split}
\mathcal{A}_{gg\ttZ}^{(2)} = & \sum_{k=0}^2 \left(\frac{N_f}{N_c}\right)^k
\left(v_tA^{(2)}_{k,V}+a_tA^{(2)}_{k,A}\right) \\ 
 & + \frac{1}{N_c} \left(\left(\sum_{i=1}^{N_f} v_i\right)
A^{(2)}_{1q,V} + v_tA_{1t,V}^{(2)} + a_bA^{(2)}_{1b,A} + a_tA^{(2)}_{1t,A}\right)\\
 & + \frac{N_f}{N_c^2} \left(\left(\sum_{i=1}^{N_f} v_i\right)
A^{(2)}_{2q,V} + v_tA_{2t,V}^{(2)} + a_bA^{(2)}_{2b,A} + a_tA^{(2)}_{2t,A}\right)\ ,
\label{eq:partA_Nf}
\end{split}
\end{equation}
where the amplitudes $A^{(2)}_{k,V/A}$ involve diagrams containing
 $k=0,1,2$ quark loops (as in the left diagram of
Fig.~\ref{fig:feyndiags} for $k=1$) and the $Z$
boson coupling through vector and axial-vector currents to the external
top-quark line;
the $A^{(2)}_{1y,V/A}$ are
amplitudes with one quark loop (where we use $y=q$ for the first two
families of massless quarks, and $y=b$ or $y=t$ for bottom or top
quarks) and the $Z$ boson coupling
to it (as in the central diagram of
Fig.~\ref{fig:feyndiags}); and finally the $A^{(2)}_{2y,V/A}$ are amplitudes
with two quark loops and the $Z$ boson coupling to one of them (as in
the right diagram of Fig.~\ref{fig:feyndiags}).
Notice that the axial-vector amplitudes $A^{(2)}_{ky,A}$ ($k=1,2$) include
only contributions from (massless) bottom-quark and (massive) top-quark
loops as the corresponding contributions from the first two families
of massless quarks vanish due to axial anomaly cancellation.

When analyzing the Feynman integral content of the amplitudes in
Eq.~\eqref{eq:partA_Nf} we observe that the
Feynman integrals encountered in $A^{(2)}_{k,V/A}$ ($k=0,1,2$) are all
found in $\ttH$ production
(see~\cite{FebresCordero:2023pww,Agarwal:2024jyq,Chen:2026bxb}), while
the Feynman integrals in $A^{(2)}_{2y,V/A}$ are all simpler one-loop
squared Feynman integrals. Feynman integrals in $A^{(2)}_{1y,V/A}$ are
somewhat richer, including terms that can be associated to $\ttW$
production (see~\cite{Becchetti:2025qlu}) when the $Z$ boson couples
to the light-fermion line between the two external gluons, as well as
terms that have not been presented in the literature so far. Those include
the planar Feynman integral family in which the $Z$ boson couples to
the light-fermion line
not between the two external gluons
or the two internal gluons (which we denote throughout this work as $\Tone$),
and the non-planar Feynman integral family in which the $Z$ boson
couples to the light-fermion line between the two internal gluons (which we denote as $\Ttwo$).
In this article we describe the analytic structure of the Feynman
integral family $\Tone$ by computing in a compact way the analytic
form of the differential equations that the corresponding master integrals
fulfill.

The family $\Tone$ depends on seven kinematical variables, which
include five external-momenta invariants, the top-quark mass, and the
invariant mass of the $Z$ boson (or its decay products). We find that
the family can be expressed in terms of 133 master integrals. We
compute those master integrals with the method of differential
equations~\cite{Kotikov:1990kg,Kotikov:1991pm,Bern:1993kr,Remiddi:1997ny,Gehrmann:1999as,Henn:2013pwa},
in particular constructing a basis that renders the differential
equations in $\epsilon$-factorized form~\cite{Henn:2013pwa}. This basis
is shown in full in Appendix~\ref{app:2looppbox}. Furthermore, we lift
the full analytic form of the differential equations by constructing a
set of 133 one-forms, all of which we present as $\dlog$ forms. This
lets us solve numerically the differential equations by using
powerful technologies developed in recent years for this task, including
the usage of the auxiliary mass flow
method~\cite{Liu:2017jxz,Liu:2021wks,Liu:2022tji} for computing
precise boundary values as implemented in
the \amflow{} package~\cite{Liu:2022chg,Huang:2026rjb}, the usage of
generalized series expansion for solving the master integrals
differential equations~\cite{Moriello:2019yhu} as implemented in
\diffexp{}~\cite{Hidding:2020ytt}, as well as the usage of an approach
recently introduced by Abreu, Guerreiro and Page~\cite{Abreu:2026vxw}
based on Chebyshev approximations for solving differential equations
like the ones we have constructed.

The rest of this article is organized as follows. In
section~\ref{sec:kinematics} we set our notation and conventions, we
specify the algebraic functions that we employ to write our basis of
master integrals, and describe the vector space defined by the $\Tone$
family. In section~\ref{sec:deq} we illustrate
our procedure to build
the basis of master integrals as well as the techniques employed to
write the differential equations in terms of $\dlog$ forms. In
section~\ref{sec:numerics} we present our numerical evaluations and
validation strategies. In the same section we also describe
the ancillary files provided
with this article
to give full machine-readable access to our results. We conclude 
in section~\ref{sec:conclusions} with
some final remaks.
Appendix~\ref{app:2looppbox} provides in full the integral basis we
have constructed.

\section{Scattering Kinematics and Integral Family}
\label{sec:kinematics}

We consider the gluon-initiated parton channel
($gg\rightarrow t\bar{t}Z$) of the $pp\rightarrow t\bar{t}Z$
scattering process~\footnote{A complete leading-color calculation would
also include $q\bar q$-initiated channels} with the following
assignments of momenta:
\begin{equation}
  \label{eq:external-legs-momenta}
  g(p_4)+g(p_5)\rightarrow t(-p_1)+\bar{t}(-p_2)+Z(-p_3)\,,
\end{equation}
where all momenta are taken as incoming and momentum conservation is
expressed as $\sum_{i=1}^{5}p_i=0$. Momenta satisfy the following
on-shell conditions,
\begin{equation}
    p_1^2 = p_2^2 = m_t^2, \quad p_3^2 = q^2, \quad p_4^2 = p_5^2 = 0\,,
\end{equation}
where $m_t$ is the mass of the top quark ($t$), and we have expressed the on-shell condition of the $Z$ gauge boson in
terms of a generic variable $q^2$. All kinematic invariants  $v_{ij} =
2p_i \cdot p_j$ can be written in terms of a set of seven independent ones
which we choose as follows,
\begin{equation}
  \label{eq:vij-indep}
    \vec{x} = \{v_{12}, v_{23}, v_{34}, v_{45}, v_{15}, q^2, m_t^2\}\,,
\end{equation}
and use the following relations for the remianing $v_{ij}$,
\begin{eqnarray}
\label{eq:vij-dep}
  v_{13} &=& v_{45} - v_{12} - v_{23} - 2m_t^2 - q^2\,, \\
  v_{14} &=& v_{23} - v_{45} - v_{15} + q^2\,, \nonumber\\
  v_{24} &=& v_{15} - v_{23} - v_{34} - q^2\,, \nonumber\\
  v_{25} &=& v_{34} - v_{12} - v_{15} - 2m_t^2 + q^2\,, \nonumber\\
  v_{35} &=& v_{12} - v_{34} - v_{45} + 2m_t^2- q^2\,.\nonumber
\end{eqnarray}
In terms of these invariants, the physical phase space is defined by
the following inequalities, 
\begin{eqnarray}
\label{eq:physical-space}
  m_t^2 > 0 \ , &\qquad &q^2 > 0\ , \qquad
  \vij{12} \ge 2\, m_t^2\ , \qquad \vij{23} \ge 2\, m_t\, q\ ,  \qquad \vij{34} \le 0 \ , \\
   \vij{15} \le 0\,, &\qquad&\vij{45} \ge (2 m_t + q)^2 \ , \qquad \det G(p_i,p_j,p_k) \ge 0\ , \qquad \det G(p_1, p_2, p_3, p_4) \le 0\ ,\nonumber
\end{eqnarray}
where $q=\sqrt{q^2}$, the indices $i,j,k=1,\dots, 5$, and the Gram
matrix $G$ is defined as $G(q_1,\ldots,q_n)_{ij}=q_i\cdot q_j$.

\subsection{The Penta-Box Integral Family $\Tone$}
\label{subsec:T1}

In this paper we consider the penta-box integral family $\Tone$ defined by
the following Feynman integral:
\begin{equation}
 \label{eq:T1-Feynint}
 \Tone[\vec{\nu}] = \int \frac{d^D\ell_1}{i\pi^{D/2}}\frac{d^D\ell_2}{i\pi^{D/2}}
 \frac{\rho_9^{-\nu_9}\rho_{10}^{-\nu_{10}}\rho_{11}^{-\nu_{11}}}
 {\rho_1^{\nu_1}\rho_2^{\nu_2}\rho_3^{\nu_3}\rho_4^{\nu_4}\rho_5^{\nu_5}\rho_6^{\nu_6}
   \rho_7^{\nu_7}\rho_8^{\nu_8}}\ ,
\end{equation}
where $D=4-2\epsilon$, $\ell_1$ and $\ell_2$ are loop momenta,
$\rho_i$ are inverse propagators,  and $\vec\nu=(\nu_1,\ldots,\nu_{11})$ is a vector of 
integers representing the propagator powers. In order to express all
scalar products between external and loop momenta in terms of inverse propagators
we introduce the auxiliary inverse propagators $\rho_9$, $\rho_{10}$,
and $\rho_{11}$, such that they can only appear in the numerator and
have therefore negative exponents ( $\nu_{9,10,11}<0$).
The explicit inverse propagators of the $\Tone$ family are given by the following expressions:
\begin{figure}[ht]
\includegraphics[scale=1]{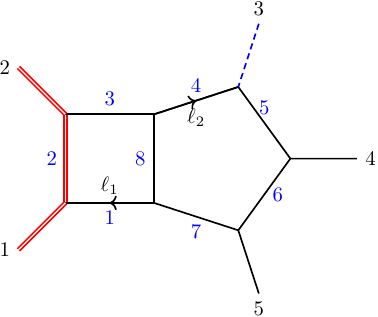}
 \caption{The propagator structure associated to the $\Tone$ integral family,
with the routing of loop momenta $\ell_i$ ($i=1,2$) chosen as in
Eq.~\eqref{eq:T1-props}. The red double lines represent massive propagators
or external on-shell momenta (with mass $m_t$), the black solid lines represent
massless propagators or external (massless) on-shell momenta, and the blue dashed line
represents an external off-shell momentum ($q^2$ of $Z$ boson leg). The integers labeling the external
lines refer to the corresponding momenta $p_i$ ($i=1,\cdots,5$) as defined in
Eq.~\eqref{eq:external-legs-momenta}, while the blue integers labeling
the internal lines correspond to the
inverse propagators $\rho_j$ ($j=1,\cdots,8$) as defined in
Eq.~\eqref{eq:T1-props}.}
 \label{fig:T1}
\end{figure}
\begin{equation}
  \label{eq:T1-props}
\begin{aligned}
  \rho_1 &= \ell_1^2\,, & 
  \rho_5 &= (\ell_2 + p_3)^2\,, & 
  \rho_9 &= (\ell_2 + p_2)^2 - m_t^2\,, \\
  \rho_2 &= (\ell_1 + p_1)^2 - m_t^2\,, & 
  \rho_6 &= (\ell_2 + p_{34})^2\,, & 
  \rho_{10} &= (\ell_1 + p_3)^2 - q^2\,, \\
  \rho_3 &= (\ell_1 + p_{12})^2\,, & 
  \rho_7 &= (\ell_2 - p_{12})^2\,, & 
  \rho_{11} &= (\ell_1 + p_{34})^2\,, \\
  \rho_4 &= \ell_2^2\,, & 
  \rho_8 &= (\ell_2 - \ell_1 - p_{12})^2\,, &
\end{aligned}
\end{equation}
where $p_{ij} = p_i + p_j$. This propagator structure is illustrated in Fig.~\ref{fig:T1}. 

Via integration-by-parts (IBP)
reduction~\cite{Tkachov:1981wb,Chetyrkin:1981qh,Laporta:2000dsw}, the
$\Tone$ family can be expressed in terms of $N_p = 133$ master integrals,
organized in 70 sectors
corresponding to 70 propagator structures. We have
computed this employing the software
packages \fire{}~\cite{Smirnov:2019qkx,Smirnov:2025prc},
\kira{}~\cite{Maierhofer:2017gsa,Klappert:2020nbg,Lange:2025fba}, and
\litered{}~\cite{Lee:2013mka}.  
Our choice of master integrals for the $\Tone$ family is presented in
detail in Appendix~\ref{app:2looppbox} and explicitly provided in ancillary
files, as discussed in section~\ref{sec:numerics}. They are algebraic functions of
the $v_{ij}$ invariants containing the following square roots:
\begin{align}
  r_1 &= \sqrt{\gram{1}}\ , \ \  r_2 = \sqrt{\gram{2}}\ , \label{eq:r2}\ \ 
  r_3 = \sqrt{\gram{3}}\ , \ \   r_4 = \sqrt{\gram{4}}\ ,\ \
  r_5 = \sqrt{\gram{5}}\ , \\[8pt]
  r_6 &= \sqrt{\cayley{1}}\ ,\ \
  r_7 = \sqrt{\left[(2m_t^2+v_{12})(m_t^2+q^2+v_{23}) - m_t^2(q^2+v_{45})\right]^2 - 4 m_t^4 q^2 v_{45}}\, \\[8pt]
  r_8 &= \sqrt{(2 m_t^2 + v_{12}) \left[ (2 m_t^2 + v_{12}) (q^2 - v_{15} + v_{23})^2 + 4 m_t^2 v_{34} v_{45} \right]}\,, \\[8pt]
  r_9 &= \sqrt{\Delta_5}\ , \qquad
  r_{10} = \sqrt{\gram{6}} \,, \qquad
  r_{11} = \sqrt{\gram{7}}\,, \qquad 
  r_{12} = \sqrt{\gram{8}}\,, \\[8pt]
  r_{13} &= \sqrt{\left[v_{23}v_{34} - q^2v_{24} -
(q^2+v_{34})v_{45}\right]^2 - 4m_t^2 v_{34}
v_{45}(q^2+v_{34})}\,,\label{eq:r13}
\end{align}
where we have identified the following Gram determinants:
\begin{align}
 \gram{1} &= -4\,\mathrm{det}\,G(p_1+p_2,p_3) =(2 m_t^2 - q^2 + v_{12})^2 - 2 (2 m_t^2 + q^2 + v_{12}) v_{45} + v_{45}^2 \,,\\
 \gram{2} &= -4\,\mathrm{det}\,G(p_1,p_2+p_3) = (q^2 + v_{23} - v_{45})^2 - 4 m_t^2 v_{45}\,, \\
 \gram{3} &= -4\,\mathrm{det}\,G(p_2,p_3) = v_{23}^2-4m_t^2q^2\,, \\ 
 \gram{4} &= -4\,\mathrm{det}\,G(p_2,p_3+p_4) = (q^2 - v_{15} + v_{34})^2 -4 m_t^2 (q^2 + v_{34}) \,, \\ 
 \gram{5} &= -4\,\mathrm{det}\,G(p_1,p_2) = v_{12}^2-4m_t^4\,, \\ 
 \gram{6} &= -4\,\mathrm{det}\,G(p_1,p_3+p_4) = 4 m_t^4 + (v_{12} + v_{15})^2 + 4 m_t^2 (-q^2 + v_{12} + v_{15} - v_{34})\,, \\ 
 \gram{7} &= -4\,\mathrm{det}\,G(p_1,p_3) = v_{13}^2-4m_t^2q^2\,, \\ 
 \gram{8} &= -4\,\mathrm{det}\,G(p_2,p_1+p_3) =(2 m_t^2 + v_{12} + v_{23})^2 - 4 m_t^2 v_{45} \,, \\ 
 \Delta_5 &= 16\,\mathrm{det}\,G(p_1,p_2,p_3,p_4) \,.
\end{align}
Furthermore, we found one Cayley determinant corresponding to
\begin{equation}
 \cayley{1} =   (2 m_t^2 + v_{12}) \left[ (2 m_t^2 + v_{12}) (q^2 + v_{23})^2 - 4 m_t^2 q^2 v_{45} \right]\;.
\end{equation}
Every algebraic function that appears in the differential equations
that we will compute is a result of our introduction of these roots as
normalization factors.

\section{Differential Equations in Analytic Form}
\label{sec:deq}
For integrals involving multiple scales, the method of differential
equations remains the key method for computing master integrals.
While the construction of the analytic form of the differential
equations remains challenging, a major simplification can be achieved
by choosing a basis of master integrals that satisfy a set of
differential equations in $\epsilon$-factorized form~\cite{Henn:2013pwa}.
If we are then able to express the analytic form of such differential
equations in terms of a set of $\dlog$ forms, then we say the basis of
master integrals is in \textit{canonical} form.
So far there is no generic multi-scale method for showing how or if it is
possible to find such canonical form, though great
theoretical progress has been achieved~\cite{Lee:2014ioa,Gituliar:2017vzm,Prausa:2017ltv,Meyer:2017joq,Lee:2020zfb,Dlapa:2020cwj,Dlapa:2021qsl,Henn:2020lye,Chen:2022lzr,Dlapa:2022wdu,Gorges:2023zgv}. In this
section, we briefly describe our approach to the computation of the
$\Tone$ family of master integrals in canonical form, which largely
follows the approach presented
in~\cite{FebresCordero:2023pww,Abreu:2020jxa,Abreu:2021smk,Tschernow:2022kit,Becchetti:2025qlu}.

We denote a basis of master integrals for some integral family by $\vec{J} =
\vec{J}(\vec{x},\epsilon)$, where $\vec{x}$
are the kinematic invariants (see equation~\eqref{eq:vij-indep}) and $\epsilon$ is the dimensional
regulator $\epsilon = (4-D)/2$. The master integrals satisfy a system
of first-order partial differential equations of the form,
\begin{equation}
  \frac{\partial \vec{J}}{\partial x_i} = B_i(\vec{x}, \epsilon) \, \vec{J}\ ,
\end{equation}
where the $B_i(\vec{x}, \epsilon)$ are $N_p \times N_p$
matrices, with $N_p$ the dimension of the vector space associated to
the integral family (for $\Tone$,
$N_p=133$). If the basis
choice $\vec{J}$ contains only integrals in the family, like the ones
defined in Eq.~\eqref{eq:T1-Feynint}, then IBP reduction implies
that the differential equation
matrices are rational in $\vec{x}$ and $\epsilon$. To simplify
the construction and solving
these differential equations one looks
for a canonical basis $\vec{I}$, related to the original basis by
$\vec{J} = U\vec{I}$, such that the differential equations take the
$\epsilon$-factorized form
\begin{equation}
\frac{\partial \vec{I}}{\partial x_i} = \epsilon \, A_i(\vec{x}) \, \vec{I}\ .
\end{equation}
The differential equation matrices $A_i$ and $B_i$ are then related via
the change-of-basis matrix $U$ such that:
\begin{equation} 
\label{eq:DEtransform} \epsilon \, A_i(\vec{x}) = U^{-1}B_i(\vec{x},
\epsilon)U - U^{-1} \frac{\partial U}{\partial x_i}\ .  
\end{equation}
Notice that if $U$ contains entries that are
rational or algebraic in $\vec{x}$, and rational in $\epsilon$, then
$A_i(\vec{x})$ will be matrices with entries that generically are
algebraic functions of $\vec{x}$ and rational functions of $\epsilon$.
It is customary to combine the differential equations into the
total-differential form
\begin{equation}
\label{eq:dlogDE}
\textrm{d}\vec{I} = \epsilon \, \sum_{\alpha = 1}^{\kappa} \,
M_{\alpha} \, \omega_{\alpha} \,  \vec{I}\ ,
\end{equation}
where $\textrm{d} = \sum_i \textrm{d}x_i \, \partial_{x_i}$, and the
$\omega_{\alpha}$ are $\kappa$ linearly independent one-forms. In
canonical form, all those one-forms are written in terms of $\dlog$
forms. 
The $M_{\alpha}$ are $N_p \times N_p$ matrices with entries that are
rational numbers.

Next we describe the procedure we have followed
to construct a
canonical basis $\vec{I}$ for the family $\Tone$, alongside the
corresponding set of $\dlog$ forms and rational number matrices
$M_{\alpha}$.

\subsection{Construction of the Integral Basis} 
We start from a choice of master integrals as determined by the
Laporta algorithm~\cite{Laporta:2000dsw},
and search for a transformed basis 
that renders the differential equations linear in $\epsilon$:
\begin{equation} 
B_i(\vec{x}, \epsilon) = B_i^{(0)}(\vec{x}) + \epsilon \, B_i^{(1)}(\vec{x}).
\label{eq:eplinear}
\end{equation}
For this step, we explore the $\epsilon$ dependence of the
differential equations efficiently by evaluating at a numeric kinematic
point while keeping full $\epsilon$ dependence. We use \fire{}~\cite{Smirnov:2019qkx,Smirnov:2025prc}
together with \litered{}~\cite{Lee:2013mka} to perform the IBP reductions,
working in a finite field $\mathbb{F}_p$ with $p$ a prime number. 
Additionally, we work in a bottom-up fashion, starting from
sectors with the fewest propagators, up towards the top sector.

For integrals with a low number of propagators, we search for
candidate master integrals to satisfy~\eqref{eq:eplinear} through a
collection of integrals with raised propagators powers. These
integrals often require normalizations by rational functions of
$\epsilon$, which can be inferred from numerical evaluations of the
differential equations.  For integrals with a higher number of
propagators, we employ both raised propagators and tensor insertions.
We also employ $\epsilon$-dimensional scalar products of loop
momenta~\cite{Abreu:2018rcw} in integrals with five external legs,
that is:
\begin{equation} 
\label{eq:muij} 
  \mu_{ij} = \ell_i^{[d-4]} \, \cdot \ell_j^{[d-4]}
   = \frac {\det 
        G \begin{pmatrix} \ell_i,p_1,p_2,p_3,p_4 \\
                          \ell_j,p_1,p_2,p_3,p_4 
           \end{pmatrix} }{ \det G(p_1,p_2,p_3,p_4) }\ , \quad i,j = 1,2\ ,
\end{equation}
where we write the loop momenta in terms of a 4-dimensional and
an
$\epsilon$-dimensional piece as $\ell_i = (\ell_i^{[4]}, \,
\ell_i^{[d-4]})$, and have introduced the Gram determinant
\begin{equation}
\label{eq:Gram} 
    \det G 
        \begin{pmatrix} a_1, \ldots, a_n \\ 
                        b_1, \ldots, b_n 
        \end{pmatrix} = \det (a_i \cdot b_j)\ ,
\end{equation}
and the symmetric Gram determinant
\begin{equation}
\label{eq:symGram} 
    \det G(a_1, \ldots, a_n) =  \det (a_i \cdot a_j)\ .
\end{equation}

With a basis satisfying Eq.~\eqref{eq:eplinear} the $\epsilon^0$
term in the transformation law for the differential equations
\eqref{eq:DEtransform} reads
\begin{equation}
\label{eq:epsbasistransform} 
  \frac{\partial}{\partial x_i} U = B_i^{(0)}(\vec{x})\, U\ .  
\end{equation}
This relation then constraints the transformation $U$, such that solving it
leads to $\epsilon$-factorized differential equations.  One can solve
such equation using for example a Magnus series expansion (see
e.g.~\cite{Argeri:2014qva}), though in practice,
as we discuss next, we work sequentially on small sectors and make
partial changes to our basis to reach $\epsilon$-factorization.

We first restrict ourselves to diagonal entries,
for which equation
\eqref{eq:epsbasistransform} yields a collection of $1\times1$
systems. We find that these systems take the form
\begin{equation}
\label{eq:normalizationDE}
  \frac{\partial}{\partial x_i}u = b_i u\ , \quad b_i =
\frac{\partial}{\partial x_i} \log(\tilde{b})\ ,
\end{equation}
where $u$ and $b_i$ are diagonal entries of $U$ and $B_i^{(0)}$
respectively. Then $u$ can be obtained by computing $b_i$, for example
through a functional reconstruction approach (see
e.g.~\cite{vonManteuffel:2014ixa,Peraro:2016wsq}), and integrating.
This $u$ is the associated normalization of the
corresponding integral. It should be noted that while the $b_i$ are
rational, $u$ can be algebraic.

After removing the diagonals of $B_i^{(0)}$, we move on to
off-diagonal entries. We assume that the block $B_i^{(0)}$ is strictly
lower-triangular. For simplicity, consider a $2\times2$ block, we then
have
\begin{equation}
  \frac{\partial}{\partial x_i} \, U = \begin{pmatrix} 0 & 0 \\ b_{10,i} & 0 \end{pmatrix} U, 
  \quad \textrm{where } b_{10,i} = \frac{\partial}{\partial x_i} \tilde{b}_{10}\, ,
\end{equation}
which is solved by
\begin{equation}
  U = \begin{pmatrix} 1 & 0 \\ \tilde{b}_{10} & 1 \end{pmatrix}\ .
\end{equation}
This corresponds to subtracting the second integral in the block by
the first integral with a factor of $\tilde{b}_{10}$, which can be
obtained by analytically reconstructing $b_{10,i}$ and integrating. We
note that due to the introduction of possible algebraic prefactors $u$
to the integrals in the previous step, $b_{10,i}$ and thus
$\tilde{b}_{10}$ may also be algebraic. Larger blocks can be handled
similarly.

If the block $B_i^{(0)}$ is not strictly lower-triangular, then
different approaches must be used. In our case, $B_i^{(0)}$ turns out
to be strictly lower-triangular.

As a result we obtain
a master integral basis which renders
their corresponding differential equations in $\epsilon$-factorized
form. We present in full this basis in Appendix~\ref{app:2looppbox}
and give access to it through machine readable files as we discuss in
section~\ref{sec:ancillary}.

\subsection{Differential Equations from Numeric Samples}
With the differential equations written in $\epsilon$-factorized form
we move forward to study in detail their analytic structure. We start by
making a numeric test to find the number $\kappa$ of
linearly-independent one-forms in equation~\eqref{eq:dlogDE}, as
originally introduced in Ref.~\cite{Abreu:2020jxa}. All entries
in the differential equation matrices are evaluated in multiple
kinematic points $\vec x_i$ and from those samples we build matrices
until one observes
that their ranks saturate. With that we find that
\begin{equation}
\label{eq:alphabetdimension}
  \kappa = 133\ .
\end{equation}
Through a Gauss-Jordan
elimination procedure, we then choose a set
of $\kappa$ linearly-independent entries of the differential equation
matrices, which we proceed to
determine analytically. From those expressions we find
the $\omega_\alpha$ one-forms in analytic form, and from those we lift
the full analytic expression of the differential equations by
determining the $M_\alpha$ matrices in \eqref{eq:dlogDE} from
numerical samples.
We notice
that although $\kappa$ and $N_p$ turn out to be equal, this
is accidental for the Feynman integral family $\Tone$.

All $\omega_\alpha$ one-forms turn out to be $\dlog$ forms
that can be written as
\begin{equation} 
\label{eq:dlogform} 
  \omega_{\alpha} = \textrm{d}\, \log(W_{\alpha})\ .
\end{equation}
with $W_\alpha$ a rational or algebraic functions of the invariants
$x_i$. The latter contain
explicit square roots of polynomials of kinematic variables, giving
rise to non-trivial
Galois transformation properties. We call the $W_\alpha$ functions
\textit{letters}. 

We start analyzing letters that do not involve square roots, and thus
have trivial Galois transformations. We call those \emph{even}
letters.
Any $\dlog$ form $\omega_{\alpha}$ associated to an even letter can be
expressed in terms of rational functions $r_{\alpha,i}$:
\begin{equation}
  \label{eq:evenletterexpansion}
\omega_{\alpha} = \sum_i r_{\alpha, i} \, \textrm{d}x_i\ ,
\end{equation}
such that
\begin{equation}
  r_{\alpha, i} = \frac { \frac{\partial}{\partial x_i}
W_{\alpha} } {W_{\alpha}}\ .
\end{equation}      
Thus, irreducible polynomial factors of the denominators of the
$r_{\alpha,i}$ are candidate even letters. They can be read off
from the denominators of rational entries in the differential
equations. We obtain those factors by functional reconstruction techniques
(see e.g.~\cite{Peraro:2016wsq,Klappert:2019emp}).
Alternatively, the even letters can be predicted directly from the
integrand as the Landau singularities~\cite{Landau:1959fi,Eden:1966dnq} of the integral family. The
public programs SOFIA~\cite{Correia:2025wtb} and
BaikovLetter~\cite{Jiang:2024eaj} compute these singularities and recover our set of even letters.

Next we consider letters that depend on square roots, and which
therefore have non-trivial Galois transformations. Given that we
introduce square roots as multiplicative factors in our basis of master
integrals, the algebraic entries of the
differential equation matrices (and therefore the corresponding
$\dlog$ forms) pick up a
sign under Galois transformations. We call such letters
\emph{odd} letters. 

By numerically evaluating the differential equations while
keeping the introduced square roots symbolic, we find that the corresponding
entries of the differential equations take the form
\begin{equation}
\label{eq:algebraicDEentries} r_{\alpha, i} =
\frac{1}{\sqrt{\Delta}} \frac {f(\vec{x})}
{\Pi_{\beta}(W_{\beta}^{\textrm{even}})^{q_{\alpha
\beta}}}\ ,
\end{equation}
where $\sqrt{\Delta}$ is the relevant square root, $f(\vec{x})$ is a
polynomial in the kinematic invariants $x_i$,
and $q_{\alpha\beta} \in \{0,1,2\}$.
Our first strategy of obtaining odd letters is to directly integrate
such expression. Since the relevant square root is
known, we reconstruct the rational portion of
\eqref{eq:algebraicDEentries}. 
As denominator factors are known, the full denominators can be
easily obtained by evaluating the differential equation entries on various
univariate slices~\cite{Abreu:2018zmy} and doing univariate polynomial
division. Afterwards, only the numerator needs
to be functionally reconstructed. 

In the integration results, we look for logarithms with algebraic
arguments, and collect odd letter candidates, which we validate later
by fitting against the differential equations once we have a complete
basis of letters.

As an alternative to direct integration, we adopt an
\textit{ansatz} approach as described in~\cite{FebresCordero:2023pww}. We build
ans\"atze for letters using the function
\begin{equation}
\label{eq:omegaFunction} \Omega_1(w, \Delta) = \frac{w -
\sqrt{\Delta}}{w + \sqrt{\Delta}}\ ,
\end{equation}
where $w$ is a polynomial in the kinematic invariants.
consider a $\dlog$ form arising fom $\Omega_1(W, \Delta)$:
\begin{equation}
\label{eq:expandedOmegadlog}
\textrm{d}\,\log(\Omega_1(w,\Delta)) = \frac { -w(\textrm{d}\Delta) + 2\Delta(\textrm{d}w) } { \sqrt{\Delta}(w^2 -
\Delta) }\ .
\end{equation}
Then from equation~\eqref{eq:algebraicDEentries}, we see that $w^2 - \Delta$
must factorize into the even letters:
\begin{equation}
\label{eq:wfactorization}
  w^2 - \Delta \sim \Pi_{\beta} \, (W^{\textrm{even}}_{\beta})^{q_{\beta}}\ ,
\end{equation}
for some exponents $q_\beta$.
The mass dimension of $w$ must be half that of $\Delta$. We then
search through various combinations of even letters and exponents on
the RHS of Eq.~\eqref{eq:wfactorization} that satisfy the mass
dimension constraints. Similarly, the candidates are validated by
fitting against the differential equations.

Beyond $\dlog$ forms whose argument take the $\Omega_1(w,\Delta)$ form, 
we also find letters that are doubly-odd
under sign-flip Galois transformations. For such letters, the previous
approaches also apply using the function
\begin{equation}
\label{eq:omega2Function}
\Omega_2(w,\Delta_1,\Delta_2) = \frac{w -
\sqrt{\Delta_1}\sqrt{\Delta_2}}{w + \sqrt{\Delta_1}\sqrt{\Delta_2}}\ .
\end{equation}
We also ansatz letters 
with the structure
\begin{equation}
\label{eq:directintegratedletters}
\Omega_3(w, Q, \Delta) = \frac{w - Q\sqrt{\Delta}}{w +
Q\sqrt{\Delta}}\ , \quad \textrm{and} \quad
\Omega_4(w, Q, \Delta_1, \Delta_2) = \frac{w -
Q\sqrt{\Delta_1}\sqrt{\Delta_2}}{w + Q\sqrt{\Delta_1}\sqrt{\Delta_2}}\ ,
\end{equation}
where $Q$ is a polynomial in the kinematic invariants.

Some candidates for odd letters were obtained in Ref.~\cite{GFletters}
from an
extension of polynomial reduction~\cite{brown2010,Panzer:2014caa}.
Polynomial reduction eliminates the integration variables
one at a time, replacing the polynomials in the integrand by their
discriminants, mutual resultants, and leading and constant coefficients
with respect to the eliminated variable. These mark where the integration
contour can be trapped~\cite{Landau:1959fi,Eden:1966dnq}, and the procedure yields a set of kinematic polynomials containing the even letters.
If the integral is linearly reducible, i.e. at each step the polynomials
factor into linear factors in the next integration variable, it can be
evaluated by direct integration in terms of multiple polylogarithms, and
the kinematic polynomials obtained after the last step contain its
letters~\cite{brown2010,Panzer:2014caa} (see
also~\cite{Correia:2025wtb}).

The extension concerns a polynomial that is quadratic in the last remaining
integration variable, $az^2+bz+c$, with discriminant $k^2 \Delta$, where $\Delta$ is square-free and not constant. Over the field
extended by $\sqrt{\Delta}$ it factors into linear factors with roots
$z_\pm = (-b\pm k\sqrt{\Delta})/2a$, so direct integration remains possible and
would produce logarithms of the roots individually. Besides the rational
combination $z_+z_- = c/a$, this gives their ratio,
\begin{equation}
    \Omega = \frac{b + k\sqrt{\Delta}}{b - k\sqrt{\Delta}}\,, \qquad
    b^2 - k^2 \Delta = 4ac\,,
\end{equation}
which is odd under $\sqrt{\Delta}\to-\sqrt{\Delta}$, and $b^2-k^2\Delta = 4ac$
factorizes into even letters, as required by \eqref{eq:wfactorization}.
We take $\Omega$ as a candidate odd letter.

As an example, consider the $(20,7)$ entry of the differential
equations~\eqref{eq:dlogDE}, which couples $\vec{I}^{(p)}_7$ to the
derivative of $\vec{I}^{(p)}_{20}$.
On the cut of its corresponding sector,
the loop-by-loop Baikov integrand~\cite{Frellesvig:2017aai}
is $P_1^{-\epsilon}P_2^{-\epsilon}$ (up to kinematic prefactors) with
\begin{equation}
    \begin{aligned}
    P_1 &= u - 2m_t^2 - v_{12} + v_{45}\ , \\
    P_2 &= -m_t^2(u-2m_t^2-v_{12})^2
         + (q^2+v_{23}-v_{45})(2m_t^2 + v_{12} - u)\,\rho_2 - v_{45}\,\rho_2^2\ ,
    \end{aligned}
\end{equation}
and $u = \rho_3 + \rho_{10}$. Eliminating $u$, the resultant of $P_1$ and $P_2$ is
$P_2$ evaluated at the root of $P_1$,
\begin{equation}
    \mathrm{Res}_u(P_1,P_2) = -v_{45}\big(\rho_2^2 - (q^2+v_{23}-v_{45})\,\rho_2
                          + m_t^2 v_{45}\big)\,,
\end{equation}
which is quadratic in $\rho_2$ with discriminant $v_{45}^2\,r_2^2$ (see
equation~\eqref{eq:r2}). This yields the candidate
\begin{equation}
    \Omega = \frac{q^2+v_{23}-v_{45}+r_2}{q^2+v_{23}-v_{45}-r_2}\ ,
\end{equation}
which, together with the even letters, spans the $(20,7)$ entry of the
differential equations. We can check that its rationalization lies in the even letters:
\begin{equation}
    \label{eq:rationalization}
    (q^2+v_{23}-v_{45})^2 - r_2^2 = 4  m_t^2 v_{45}\ .
\end{equation}

Finally, two letters were unyielding to all of our approaches to
reconstruct them without needing too large computational effort.
We resolved those two letters by using the package from
reference~\cite{Trager}.

After we have collected a set of $\kappa$ linearly-independent $\dlog$
forms, obtaining the differential equations in analytic form just
amounts to determining the rational-number $M_\alpha$ matrices in
equation~\eqref{eq:dlogDE}. We do this by numerically evaluating the
one-forms $\omega_{\alpha}$ in
$\sum_{\alpha}M_{\alpha}\omega_{\alpha}$ on a sufficiently-large set
of phase space points, and fit the coefficients $M_{\alpha}$ against
numerical evaluations of the differential equations $A_i(\vec{x})$ at
the same points. We do this using a single finite field
$\mathbb{F}_p$, with $p = 2^{31}-1$, and verify the result with
evaluations on kinematic phase space points outside of the set used
for the fitting.

\section{Numerical Evaluations, Validation and Ancillary Files}
\label{sec:numerics}
In this section we present numerical evaluations of the master
integrals of the $\Tone$ family, together with the comparisons we use
to validate them. We also describe the ancillary files provided with
this article.

We give numerical results up to $\mathcal{O}(\epsilon^4)$ for a
selection of the integrals at points in the physical phase space of
our scattering process, defined in terms of the invariants $\vec{x}$
by the relations in Eq.~\eqref{eq:physical-space}. In the ancillary files
we provide values for all integrals through $\mathcal{O}(\epsilon^4)$.
Our numerical evaluations make use of the public packages
\amflow{}~\cite{Liu:2022chg,Huang:2026rjb} and
\diffexp{}~\cite{Hidding:2020ytt}, and of the Chebyshev-based solver
of Ref.~\cite{Abreu:2026vxw}.

\subsection{Boundary Values and Validation Strategy}
To solve the differential Eq.~\eqref{eq:dlogDE} numerically we
need the values of the basis $\vec{I}$ at a single point. We compute
them with the auxiliary mass flow
method~\cite{Liu:2017jxz,Liu:2021wks,Liu:2022tji}, as implemented in
the \amflow{}~\cite{Liu:2022chg,Huang:2026rjb} package, with
\fire{}~\cite{Smirnov:2019qkx,Smirnov:2025prc} and
\litered{}~\cite{Lee:2013mka} for the required IBP
reductions. In practice, we first numerically evaluate a set of scalar
master integrals, with 50 digits of precision and through
$\mathcal{O}(\epsilon^{10})$, at the following phase space point,
which corresponds to the boundary value also used in
Ref.~\cite{FebresCordero:2023pww} (adapted to our kinematics):
\begin{equation}
    \label{eq:boundarypoint}
    \vec{x}_0 = \left\{ \frac{7342283}{182028}, \frac{89}{11}, -\frac{5694229}{591591}, \frac{305}{3}, -\frac{52}{21}, \frac{360}{197} ,\frac{9}{56}\right\}.
\end{equation}
The figures are in units of the regularization scale. We then apply the
basis transformation into the $\epsilon$-factorized basis constructed in
section~\ref{sec:deq} and given in Appendix~\ref{app:2looppbox}.
Depending on the integral, the canonical integrals obtained in this way
are computed through $\mathcal{O}(\epsilon^4)$.
We provide the boundary
values in the ancillary files.

In the same way, we use \amflow{} to evaluate the integrals, with 50
digits of precision, directly at the phase space points in the
physical region, from Ref.~\cite{FebresCordero:2023pww} (adapted to
our kinematics):
\begin{equation}
    \label{eq:phasespacepoints}
    \begin{aligned}
        \vec{x}_1 &= \left\{ \frac{43138091}{792960}, \frac{46}{3},
-\frac{38147}{2688}, \frac{383}{5}, -\frac{61}{28}, \frac{97}{896},
\frac{25}{118} \right\}\ , \\
        \vec{x}_2 &= \left\{ \frac{34763}{765}, \frac{34}{3},
-\frac{8747}{585}, \frac{518}{5}, -\frac{36}{5}, \frac{37}{9},
\frac{176}{255} \right\}\ , \\
        \vec{x}_3 &= \left\{ \frac{1536668}{36173}, 5, -\frac{157907}{35868}, 96,
-\frac{23}{49}, \frac{62}{61}, \frac{149}{593} \right\}\ , \\
        \vec{x}_4 &= \left\{ 83647, 74098, -84386, 307009, -76978,
(125)^2, (173)^2 \right\}\ ,
    \end{aligned}
\end{equation}
where the figures are given in units of the regularization scale.
All points, including the boundary point, lie in the physical region
of phase space (see Eq.~\eqref{eq:physical-space}).

We use these independent evaluations of our master integral basis to
validate our results. We take \amflow{} values at $\vec{x}_0$ as
boundary values, then solve the differential
Eq.~\eqref{eq:dlogDE} along a path from the boundary and until
$\vec{x}_i$ ($i=1,2,3,4$) and compare the result to corresponding
\amflow{} evaluations. Agreement is a strong check of our results. We
perform the transport with two different methods: generalized series
expansions as implemented in \diffexp{}, and Chebyshev approximations
as proposed in Ref.~\cite{Abreu:2026vxw}.

\subsection{Generalized Series Expansions with \diffexp{}}
\label{sec:diffexp}

We use the differential equations to transport the master integrals
$\vec{I}$ from the boundary \eqref{eq:boundarypoint} to the points
$\vec{x}_i$ for $i=1,2,3,4$, using the method of generalized series
expansions~\cite{Moriello:2019yhu} as implemented in \diffexp{}.

We compare our transported result to a direct evaluation of the
integrals at the same points using \amflow{}, evaluated to 50 digits
of precision. We find relative agreement of at least 30 digits for all 133
integrals at all four points, through $\mathcal{O}(\epsilon^4)$.
These comparisons provide a highly nontrivial validation of the
analytic form of the differential equations that we have constructed.

In Tables~\ref{tab:x1-pentabox} and~\ref{tab:x1-boxtriangle} we show
numerical results up to $\mathcal{O}(\epsilon^4)$ at the point
$\vec{x}_1$ for a selection of master integrals. Table~\ref{tab:x1-pentabox}
contains the four penta-box integrals of the top sector 255, and
table~\ref{tab:x1-boxtriangle} the five box-triangle integrals of
sector 246, which involve five-point kinematics. Their definitions are
given in Appendix~\ref{app:2looppbox}. The integrals
$\vec{I}^{(p)}_{130}$, $\vec{I}^{(p)}_{131}$ and $\vec{I}^{(p)}_{132}$, whose
numerators contain $\mu_{ij}$ insertions, vanish through
$\mathcal{O}(\epsilon^4)$, and their first nonzero contribution appears
at $\mathcal{O}(\epsilon^5)$. In the ancillary files we provide the
values of all master integrals at the four points $\vec{x}_i$, with 50
digits and through $\mathcal{O}(\epsilon^4)$.

\begin{table}[ht]
\centering
\small
\begin{tabular}{c c c c c c}
\toprule
 & $\mathcal{O}(\epsilon^0)$ & $\mathcal{O}(\epsilon^1)$ & $\mathcal{O}(\epsilon^2)$ & $\mathcal{O}(\epsilon^3)$ & $\mathcal{O}(\epsilon^4)$ \\
\midrule
$\vec{I}^{(p)}_{130}$ & $0$ & $0$ & $0$ & $0$ & $0$ \\[4pt]
$\vec{I}^{(p)}_{131}$ & $0$ & $0$ & $0$ & $0$ & $0$ \\[4pt]
$\vec{I}^{(p)}_{132}$ & $0$ & $0$ & $0$ & $0$ & $0$ \\[4pt]
$\vec{I}^{(p)}_{133}$ & $-0.1666666667$
 & \begin{tabular}[c]{@{}r@{}}$1.681839586$\\$-1.047197551\,i$\end{tabular}
 & \begin{tabular}[c]{@{}r@{}}$-10.20929714$\\$+5.818553874\,i$\end{tabular}
 & \begin{tabular}[c]{@{}r@{}}$155.5238154$\\$-115.1077334\,i$\end{tabular}
 & \begin{tabular}[c]{@{}r@{}}$589.2417270$\\$+572.0120301\,i$\end{tabular} \\
\bottomrule
\end{tabular}
\caption{Numerical results up to $\mathcal{O}(\epsilon^4)$ for the
penta-box integrals $\vec{I}^{(p)}_{130}$ through $\vec{I}^{(p)}_{133}$ of
sector 255, evaluated at the phase space point $\vec{x}_1$ of
Eq.~\eqref{eq:phasespacepoints}. See Appendix~\ref{app:2looppbox}
for the definition of the integrals.}
\label{tab:x1-pentabox}
\end{table}

\begin{table}[ht]
\centering
\small
\begin{tabular}{c c c c c c}
\toprule
 & $\mathcal{O}(\epsilon^0)$ & $\mathcal{O}(\epsilon^1)$ & $\mathcal{O}(\epsilon^2)$ & $\mathcal{O}(\epsilon^3)$ & $\mathcal{O}(\epsilon^4)$ \\
\midrule
$\vec{I}^{(p)}_{106}$ & $0$ & $0$ & $0$
 & \begin{tabular}[c]{@{}r@{}}$1.460492651$\\$-1.283570299\,i$\end{tabular}
 & \begin{tabular}[c]{@{}r@{}}$-1.915852907$\\$+12.07700897\,i$\end{tabular} \\[4pt]
$\vec{I}^{(p)}_{107}$ & $0$ & $0$ & $0$
 & \begin{tabular}[c]{@{}r@{}}$1.460492651$\\$-1.283570299\,i$\end{tabular}
 & \begin{tabular}[c]{@{}r@{}}$1.711784854$\\$+5.462790088\,i$\end{tabular} \\[4pt]
$\vec{I}^{(p)}_{108}$ & $0$ & $0$ & $-8.961349802$
 & \begin{tabular}[c]{@{}r@{}}$39.49504304$\\$+21.42500884\,i$\end{tabular}
 & \begin{tabular}[c]{@{}r@{}}$-126.6797201$\\$+32.77737405\,i$\end{tabular} \\[4pt]
$\vec{I}^{(p)}_{109}$ & $0.5$
 & \begin{tabular}[c]{@{}r@{}}$-5.591465471$\\$-1.570796327\,i$\end{tabular}
 & \begin{tabular}[c]{@{}r@{}}$1.366758278$\\$+1.529816747\,i$\end{tabular}
 & \begin{tabular}[c]{@{}r@{}}$-110.3142972$\\$-49.98361503\,i$\end{tabular}
 & \begin{tabular}[c]{@{}r@{}}$-60.66505267$\\$-232.9177484\,i$\end{tabular} \\[4pt]
$\vec{I}^{(p)}_{110}$ & $0.5$
 & \begin{tabular}[c]{@{}r@{}}$-3.836932515$\\$+1.570796327\,i$\end{tabular}
 & \begin{tabular}[c]{@{}r@{}}$13.64329806$\\$-10.49920806\,i$\end{tabular}
 & \begin{tabular}[c]{@{}r@{}}$-20.59201165$\\$-1.299604174\,i$\end{tabular}
 & \begin{tabular}[c]{@{}r@{}}$123.4367221$\\$-18.32098983\,i$\end{tabular} \\
\bottomrule
\end{tabular}
\caption{Numerical results up to $\mathcal{O}(\epsilon^4)$ for the
box-triangle integrals $\vec{I}^{(p)}_{106}$ through $\vec{I}^{(p)}_{110}$ of
sector 246, evaluated at the phase space point $\vec{x}_1$ of
Eq.~\eqref{eq:phasespacepoints}. See Appendix~\ref{app:2looppbox}
for the definition of the integrals.}
\label{tab:x1-boxtriangle}
\end{table}

\subsection{Chebyshev Approximations}
\label{sec:chebyshev}

We employ an alternative technique to solve the differential equations
following the recent work by Abreu, Guerreiro and
Page~\cite{Abreu:2026vxw}, which is based on Chebyshev approximations
and has been found to be particularly efficient and numerically stable
for systems of differential equations in canonical form. As we have
canonical differential equations we can directly use the
\mathematica{} implementation provided in Ref.~\cite{Abreu:2026vxw}
without modifying their implementation. It works in double floating-point precision and
the only input specific to our problem is the evaluation of the
integrand which we provide in terms of the $M_\alpha$ matrices and the
derivatives $\partial_t \log W_\alpha$, where $t$ parametrizes a
straight-line path
between the boundary and target point. We transport the full
133-component vector of master integrals, unlike what was done in
Ref.~\cite{Abreu:2026vxw} where they employed a minimal set of
linearly-independent (pentagon) functions at each order.
We have employed \texttt{Claude Code} to produce the
\texttt{Mathematica} interface to the source files of
Ref.~\cite{Abreu:2026vxw} implementations.

With this, we transport the integrals to all target points in
Eq.~\eqref{eq:phasespacepoints} and compare with \amflow{} values through
$\mathcal{O}(\epsilon^4)$. All results agree to at least 10 digits.
The deviations grow with the order in $\epsilon$ from close
to machine precision (approximately 16 correct digits) at
$\mathcal{O}(\epsilon^0)$ to between 10 and 12 correct digits at
$\mathcal{O}(\epsilon^4)$.

\subsection{Ancillary Files}\label{sec:ancillary}
We provide ancillary files containing our analytic results, numerical
benchmarks and the computer scripts used for the numerical solution of
the differential equations. In this section we describe the files
included. Unless stated otherwise, all files are written in the
\mathematica{} language, and all results are given in terms of the
variables \texttt{\{v12, v23, v34, v45, v15, qsq, mtsq\}}, corresponding
to the invariants $\vec{x}$ of Eq.~\eqref{eq:vij-indep}.

\subsubsection{Analytic Results and Numerical Benchmarks}
\label{sec:anc-results}
The main directory contains:
\begin{description}
    \item[README.md] A description of all ancillary files and instructions to run the scripts.
    \item[roots.m] Contains the definition of the square roots
      $r_1,\ldots,r_{13}$ that appear in the integral basis and in the
differential equations, see Eqs.~\eqref{eq:r2}-\eqref{eq:r13}.
    \item[oneForms.m] A list of the arguments $W_\alpha$ of the 133 $\dlog$ forms that span the differential equations.
    \item[M\_alpha.m] The rational coefficient matrices $M_{\alpha}$, as in Eq.~\eqref{eq:dlogDE}.
    \item[muijs.m] Replacement rules for the expressions for
$\mu_{ij}$ insertions (see Eq.~\eqref{eq:muij}) in terms of inverse propagators $\rho_i$.
    \item[basis.m] Contains the definition of our integral basis written in terms of \fire{} integrals. It matches the information in Appendix~\ref{app:2looppbox}.
    \item[boundaries.m] Values of the $\epsilon$-factorized integral basis at the point $\vec{x}_0$ in Eq.~\eqref{eq:boundarypoint} with 50 digit accuracy, given as expressions in $\epsilon$ that are complete through $\mathcal{O}(\epsilon^4)$.
    \item[points.m] The physical phase space points in Eq.~\eqref{eq:phasespacepoints}.
    \item[benchmarks/x*.m] Benchmark numerical results with 50 digit accuracy for the $\epsilon$-factorized integrals at the points $\vec{x}_{i}$ specified in Eq.~\eqref{eq:phasespacepoints}, computed with \amflow{}. Each file contains the coefficients of $\epsilon^0$ through $\epsilon^4$ for all integrals.
\end{description}

\subsubsection{Interface to \diffexp{}}
\label{sec:anc-diffexp}
The files used for the transport with \diffexp{}, described in
section~\ref{sec:diffexp}, are:
\begin{description}
    \item[transport.wl] A script that transports the integrals from the point $\vec{x}_0$ to one of the phase space points in Eq.~\eqref{eq:phasespacepoints}, specified by a command-line argument, and compares the results with the benchmark values. The location of the \diffexp{} package is set at the top of the script.
\end{description}

\subsubsection{Interface to the Chebyshev Solver}
\label{sec:anc-chebyshev}
The subdirectory \texttt{chebyshev/} contains the interface to the
code of Ref.~\cite{Abreu:2026vxw} used in section~\ref{sec:chebyshev}.
That code is not included and has to be obtained from the ancillary
files of Ref.~\cite{Abreu:2026vxw}. The subdirectory contains:
\begin{description}
    \item[README.md] Instructions to run the script \texttt{chebyshev\_ttZ.wl}.
    \item[chebyshev\_ttZ.wl] A script that transports the integrals
from $\vec{x}_0$ to one of the points in equation
\eqref{eq:phasespacepoints}, specified by a command-line argument.  It
compares the results through $\mathcal{O}(\epsilon^4)$ with the
benchmark values and prints the maximal absolute and relative
deviations at each order in $\epsilon$.
    \item[chebyshev\_tools\_path.wl] The location of the ancillary
files of Ref.~\cite{Abreu:2026vxw}, to be set by the user.
    \item[ttz\_results\_path.wl] The location of the ancillary files described in section~\ref{sec:anc-results}, given by default as a path relative to the \texttt{chebyshev/} subdirectory.
\end{description}

\section{Conclusions}
\label{sec:conclusions}

In this article we have computed the master integrals for the two-loop
Feynman integral family $\Tone$ which contributes to the leading-color
two-loop amplitudes for $gg\to\ttZ$ with the $Z$ boson coupling to a
light-quark loop. The family depends on seven kinematic scales and
contains 133 master integrals.
We constructed a basis of master integral that satisfies
$\epsilon$-factorized differential equations and obtained the analytic
form of the differential equations in terms of 133 $\dlog$ forms.

We have evaluated the master integrals by numerically solving the
differential equations. For that we employed high precision boundary
values obtained with the auxiliary mass flow method and transported
the integrals with our differential equations to target points using
both generalized series expansions, as implemented in \diffexp{}, and
through a Chebyshev-based approach recently introduced in
Ref.~\cite{Abreu:2026vxw}. We provide corresponding scripts for
these procedures in ancillary files.

Our results are a step towards a full calculation of two-loop
leading-color amplitudes for $pp\rightarrow t\bar{t}Z$ production, as
needed at NNLO in QCD. A full computation of
all required master integrals for this process
is left to future work.

\section*{Acknowledgements}
%
%
The work of F.F.C., L.R.\ and Y.T.\ is supported in part by the U.S. Department
of Energy under grant DE-SC0010102. 
M.K. acknowledges financial support through the DGAPA-PAPIIT grant IA103126 at
UNAM, and the SECIHTI “Ciencia B\'{a}sica y de Frontera” grant CBF-2025-I-615.
L.R. acknowledges the Aspen Center for Physics, supported by National Science
Foundation grant PHY-2210452, and its kind hospitality while she was
working on this project.
G.F.’s research was supported by the European Research Council (ERC)
under the European Union’s research and innovation program grant
agreement ERC-AdG-885414 (’Ampl2Einstein’).
The computing for this project was partly performed on the HPC cluster at the
Research Computing Center at the Florida State University (FSU).

\appendix
\section{Master Integral Basis for the $\Tone$ Feynman Integral Family}
\label{app:2looppbox}

In this appendix we collect the definition of all master integrals
appearing in our calculation of the $\Tone$ Feynman integral family
given in Eq.~\eqref{eq:T1-Feynint}. They are organized in subsections
from the integrals with the least (3) to the integrals with the most
(8) propagators. The information provided in the following specifies
each integral exactly and can be embedded in any common software that
computes Feynman integrals to reproduce our results.
For each master integral we provide in the following:
\begin{itemize}
 \item The \textbf{IBP sector}: A binary code computed for each integral sector, i.e.
for each group of integrals that share the same set of inverse propagators with
positive powers $\vec{\nu} =\{\nu_1,\ldots,\nu_{11}\}$, according to:
 \begin{equation*}
   \textrm{sector} \equiv \sum_{n=1}^{11} 2^{n-1}\Theta(\nu_n-1/2)\,.
 \end{equation*}
 \item A \textbf{Figure}: A diagram that contains the associated
   propagators represented according to the convention used and
   explained in Fig.~\ref{fig:T1}.
 \item Some \textbf{numerator insertions}: the
corresponding numerator insertions $\mathcal{N}_j^{(p)}$, where the apex
refers to the $\Tone$ topology while
the index $j$ is an integer between 1 and 133, such that each given integral is defined as
\begin{equation*}
 \vec I^{(p)}_j = \int \frac{d^d\ell_1}{i\pi^{d/2}}\frac{d^d\ell_2}{i\pi^{d/2}}
 \frac{\mathcal{N}^{(p)}_j}{\rho_1^{\nu_1}\rho_2^{\nu_2}\rho_3^{\nu_3}\rho_4^{\nu_4}\rho_5^{\nu_5}\rho_6^{\nu_6}\rho_7^{\nu_7}\rho_8^{\nu_8}}\,,
\end{equation*}
with $\nu_i \in \{0,1\}$ and all kinematic invariants and functions
are as defined in section~\ref{sec:kinematics}.
\end{itemize}

\subsection{Master Integral Definitions}
\subsection*{3-Propagator Sectors}

\masterintegral{26}{\input{diagrams/3PropSectors/dibubble26}}{\begin{equation}
    \mathcal{N}_1^{(p)} = \frac{\epsilon^2(1-2\epsilon)(1-\epsilon)}{m_t^2}
\end{equation}
}
\masterintegral{42}{\input{diagrams/3PropSectors/dibubble42}}{\begin{equation}
\mathcal{N}_2^{(p)} = \frac{\epsilon^2(1-2\epsilon)(1-\epsilon)}{m_t^2}
\end{equation}
}
\masterintegral{74}{\input{diagrams/3PropSectors/dibubble74}}{\begin{equation}
\mathcal{N}_3^{(p)} = \frac{\epsilon^2(1-2\epsilon)(1-\epsilon)}{m_t^2}
\end{equation}
}
\masterintegral{82}{\input{diagrams/3PropSectors/dibubble82}}{\begin{equation}
\mathcal{N}_4^{(p)} = \frac{\epsilon^2(1-2\epsilon)(1-\epsilon)}{m_t^2}
\end{equation}
}
\masterintegral{137}{\input{diagrams/3PropSectors/sunrise137}}{\begin{equation}
\mathcal{N}_5^{(p)} = \frac{\epsilon(1-2\epsilon)(1-3\epsilon)(2-3\epsilon)}{2m_t^2+v_{12}}
\end{equation}
}
\masterintegral{138}{\input{diagrams/3PropSectors/sunrise138}}{\begin{equation}
\mathcal{N}_6^{(p)} = \frac{\epsilon^2(1-2\epsilon)(1-3\epsilon)(2-3\epsilon)}{(1-4\epsilon)m_t^2}
\end{equation}
}
\masterintegral{145}{\input{diagrams/3PropSectors/sunrise145}}{\begin{equation}
\mathcal{N}_7^{(p)} = \frac{\epsilon(1-2\epsilon)(1-3\epsilon)(2-3\epsilon)}{v_{45}}
\end{equation}
}
\masterintegral{146}{\input{diagrams/3PropSectors/sunrise146}}{\begin{align}
\mathcal{N}_8^{(p)} &= \frac{\epsilon^2 (q^2+m_t^2+v_{23})}{\rho_2 \rho_8} \\[6pt]
\mathcal{N}_9^{(p)} &= \epsilon^2 \left( \frac{2m_t^2}{\rho_2 \rho_8} - \frac{q^2+v_{23}}{\rho_5 \rho_8} \right)
\end{align}
}
\masterintegral{148}{\input{diagrams/3PropSectors/sunrise148}}{\begin{equation}
\mathcal{N}_{10}^{(p)} = \frac{\epsilon(1-2\epsilon)(1-3\epsilon)(2-3\epsilon)}{q^2}
\end{equation}
}
\masterintegral{162}{\input{diagrams/3PropSectors/sunrise162}}{\begin{align}
\mathcal{N}_{11}^{(p)} &= \frac{\epsilon^2 (m_t^2+v_{15})}{\rho_2 \rho_6} \\[6pt]
\mathcal{N}_{12}^{(p)} &= \epsilon^2 \left( \frac{2m_t^2}{\rho_2 \rho_6} - \frac{v_{15}}{\rho_6 \rho_8} \right)
\end{align}
}
\masterintegral{164}{\input{diagrams/3PropSectors/sunrise164}}{\begin{equation}
\mathcal{N}_{13}^{(p)} = \frac{\epsilon(1-2\epsilon)(1-3\epsilon)(2-3\epsilon)}{q^2+v_{34}}
\end{equation}}

\newpage
\subsection*{4-Propagator Sectors}

\masterintegral{29}{\input{diagrams/4PropSectors/dibubble29}}{\begin{equation}
\mathcal{N}_{14}^{(p)} = \epsilon^2 (1-2\epsilon)^2
\end{equation}
}
\masterintegral{45}{\input{diagrams/4PropSectors/dibubble45}}{\begin{equation}
\mathcal{N}_{15}^{(p)} = \epsilon^2 (1-2\epsilon)^2
\end{equation}
}
\masterintegral{77}{\input{diagrams/4PropSectors/dibubble77}}{\begin{equation}
\mathcal{N}_{16}^{(p)} = \epsilon^2 (1-2\epsilon)^2
\end{equation}
}
\masterintegral{85}{\input{diagrams/4PropSectors/dibubble85}}{\begin{equation}
\mathcal{N}_{17}^{(p)} = \epsilon^2 (1-2\epsilon)^2
\end{equation}
}
\masterintegral{90}{\input{diagrams/4PropSectors/dibubble90}}{\begin{equation}
\mathcal{N}_{18}^{(p)} = \epsilon^3 (1-\epsilon) r_1 \frac{1}{m_t^2}
\end{equation}
}
\masterintegral{139}{\input{diagrams/4PropSectors/triangle139}}{\begin{equation}
\mathcal{N}_{19}^{(p)} = \epsilon^2 (1-2\epsilon)(1-3\epsilon) r_5 \frac{1}{2m_t^2 + v_{12}} \left( 1 - \frac{(2-3\epsilon)\rho_1}{2(1-4\epsilon) m_t^2} \right)
\end{equation}
}
\masterintegral{147}{\input{diagrams/4PropSectors/triangle147}}{\begin{equation}
\mathcal{N}_{20}^{(p)} = \epsilon^3 r_2 \frac{1}{\rho_5}
\end{equation}
}
\masterintegral{149}{\input{diagrams/4PropSectors/triangle149}}{\begin{align}
\mathcal{N}_{21}^{(p)} &= \epsilon^3 r_1 \frac{1}{\rho_5} \\[6pt]
\mathcal{N}_{22}^{(p)} &= \frac{\epsilon^2 (2m_t^2 + v_{12})(1-2\epsilon)}{\rho_1} - \frac{\epsilon^3 (2m_t^2 + q^2 + v_{12} - v_{45})}{2\rho_5}
\end{align}
}
\masterintegral{150}{\input{diagrams/4PropSectors/triangle150}}{\begin{equation}
\mathcal{N}_{23}^{(p)} = \epsilon^3 r_3 \frac{1}{\rho_5}
\end{equation}
}
\masterintegral{153}{\input{diagrams/4PropSectors/triangle153}}{\begin{align}
\mathcal{N}_{24}^{(p)} &= \epsilon^3 r_1 \frac{1}{\rho_1} \\[6pt]
\mathcal{N}_{25}^{(p)} &= \frac{\epsilon^2 (1-2\epsilon) q^2}{\rho_5} - \frac{\epsilon^3 (2m_t^2 + q^2 + v_{12} - v_{45})}{2\rho_1}
\end{align}
}
\masterintegral{154}{\input{diagrams/4PropSectors/triangle154}}{\begin{align}
\mathcal{N}_{26}^{(p)} &= \epsilon^3 r_3 \frac{1}{\rho_2} \\[6pt]
\mathcal{N}_{27}^{(p)} &= \epsilon^3 r_3 \frac{1}{\rho_8} \\[6pt]
\mathcal{N}_{28}^{(p)} &= \frac{\epsilon^2 q^2 (m_t^2 + q^2 + v_{23})}{\rho_2 \rho_5} - \epsilon^3 (2q^2 + v_{23}) \left( \frac{1}{\rho_2} + \frac{1}{2\rho_8} \right)
\end{align}
}
\masterintegral{165}{\input{diagrams/4PropSectors/triangle165}}{\begin{equation}
\mathcal{N}_{29}^{(p)} = \epsilon^2 (1-2\epsilon)(1-3\epsilon)
\end{equation}
}
\masterintegral{166}{\input{diagrams/4PropSectors/triangle166}}{\begin{equation}
\mathcal{N}_{30}^{(p)} = \epsilon^2 r_4 \frac{1}{q^2 + v_{34}} \left[ (1-2\epsilon)(1-3\epsilon) + \frac{(2m_t^2 + v_{15})\rho_3}{\rho_2 \rho_6} - \frac{v_{15} \rho_3}{2\rho_6 \rho_8} \right]
\end{equation}
}
\masterintegral{169}{\input{diagrams/4PropSectors/triangle169}}{\begin{equation}
\mathcal{N}_{31}^{(p)} = \epsilon^2 (1-2\epsilon)(1-3\epsilon)
\end{equation}
}
\masterintegral{170}{\input{diagrams/4PropSectors/triangle170}}{\begin{align}
\mathcal{N}_{32}^{(p)} &= \epsilon^3 r_4 \frac{1}{\rho_2} \\[6pt]
\mathcal{N}_{33}^{(p)} &= \epsilon^3 r_4 \frac{1}{\rho_8} \\[6pt]
\mathcal{N}_{34}^{(p)} &= \frac{\epsilon^2 (m_t^2 + v_{15})(q^2 + v_{34})}{\rho_2 \rho_6} - \epsilon^3 (q^2 + v_{15} + v_{34}) \left( \frac{1}{\rho_2} + \frac{1}{2\rho_8} \right)
\end{align}
}
\masterintegral{202}{\input{diagrams/4PropSectors/triangle202}}{\begin{align}
\mathcal{N}_{35}^{(p)} &= \epsilon^3 r_5 \frac{1}{\rho_2} \\[6pt]
\mathcal{N}_{36}^{(p)} &= \epsilon^3 r_5 \frac{1}{\rho_8} \\[6pt]
\mathcal{N}_{37}^{(p)} &= \frac{\epsilon^2 m_t^2 (2m_t^2 + v_{12})}{\rho_2 \rho_7} - \epsilon^3 (2m_t^2 + v_{12}) \left( \frac{1}{\rho_2} + \frac{1}{2\rho_8} \right)
\end{align}
}
\masterintegral{210}{\input{diagrams/4PropSectors/triangle210}}{\begin{align}
\mathcal{N}_{38}^{(p)} &= \epsilon^3 r_2 \frac{1}{\rho_2} \\[6pt]
\mathcal{N}_{39}^{(p)} &= \epsilon^3 r_2 \frac{1}{\rho_8} \\[6pt]
\mathcal{N}_{40}^{(p)} &= \frac{\epsilon^2 m_t^2 v_{45}}{\rho_2 \rho_7} - \epsilon^3 (-q^2 - v_{23} + v_{45}) \left( \frac{1}{\rho_2} + \frac{1}{2\rho_8} \right)
\end{align}
}
\masterintegral{212}{\input{diagrams/4PropSectors/triangle212}}{\begin{align}
\mathcal{N}_{41}^{(p)} &= \epsilon^3 r_1 \frac{1}{\rho_3} \\[6pt]
\mathcal{N}_{42}^{(p)} &= \frac{\epsilon^2 (1-2\epsilon) v_{45}}{\rho_5} - \frac{\epsilon^3 (2m_t^2 - q^2 + v_{12} + v_{45})}{2\rho_3}
\end{align}
}

\newpage
\subsection*{5-Propagator Sectors}
\masterintegral{31}{\input{diagrams/5PropSectors/triangleBubble31}}{\begin{equation}
\mathcal{N}_{43}^{(p)} = \epsilon^3 (1-2\epsilon) r_5
\end{equation}}
\masterintegral{47}{\input{diagrams/5PropSectors/triangleBubble47}}{\begin{equation}
\mathcal{N}_{44}^{(p)} = \epsilon^3 (1-2\epsilon) r_5
\end{equation}
}
\masterintegral{79}{\input{diagrams/5PropSectors/triangleBubble79}}{\begin{equation}
\mathcal{N}_{45}^{(p)} = \epsilon^3 (1-2\epsilon) r_5
\end{equation}
}
\masterintegral{87}{\input{diagrams/5PropSectors/triangleBubble87}}{\begin{equation}
\mathcal{N}_{46}^{(p)} = \epsilon^3 (1-2\epsilon) r_5
\end{equation}
}
\masterintegral{93}{\input{diagrams/5PropSectors/triangleBubble93}}{\begin{equation}
\mathcal{N}_{47}^{(p)} = \epsilon^3 (1-2\epsilon) r_1
\end{equation}
}
\masterintegral{122}{\input{diagrams/5PropSectors/diamondBubble122}}{\begin{equation}
\mathcal{N}_{48}^{(p)} = \frac{\epsilon^3 (1-\epsilon) v_{45} (q^2+v_{34})}{m_t^2}
\end{equation}
}
\masterintegral{151}{\input{diagrams/5PropSectors/boxBubble151}}{\begin{align}
\mathcal{N}_{49}^{(p)} &= \epsilon^3 r_6 \frac{1}{\rho_5} \\[6pt]
\mathcal{N}_{50}^{(p)} &= \epsilon^3 (1-2\epsilon) r_5
\end{align}
}
\masterintegral{155}{\input{diagrams/5PropSectors/kite155}}{\begin{align}
\mathcal{N}_{51}^{(p)} &= \epsilon^4 r_{11} \\[6pt]
\mathcal{N}_{52}^{(p)} &= \epsilon^3 r_1 \frac{m_t^2}{\rho_2} \\[6pt]
\mathcal{N}_{53}^{(p)} &= \epsilon^3 r_5 \frac{q^2}{\rho_4} \\[6pt]
\mathcal{N}_{54}^{(p)} &= \epsilon^3 r_2 \frac{q^2}{\rho_5} \\[6pt]
\mathcal{N}_{55}^{(p)} &= \epsilon^3 r_6 \frac{1}{\rho_8} \\[6pt]
\mathcal{N}_{56}^{(p)} &= \frac{\epsilon^2 m_t^2 q^2 v_{45}}{\rho_2 \rho_5} + \frac{\epsilon^3 m_t^2 (2m_t^2 - q^2 + v_{12} - v_{45})}{\rho_2}  \\ &- \frac{\epsilon^3 q^2 (q^2 + v_{23} - v_{45})}{\rho_5} - \frac{\epsilon^3 (2m_t^2 + v_{12})(q^2 + v_{23})}{2\rho_8}
\end{align}
}
\masterintegral{157}{\input{diagrams/5PropSectors/kite157}}{\begin{equation}
\mathcal{N}_{57}^{(p)} = \epsilon^4 r_1
\end{equation}
}
\masterintegral{167}{\input{diagrams/5PropSectors/boxBubble167}}{\begin{align}
\mathcal{N}_{58}^{(p)} &= \frac{\epsilon^3 v_{15} (2m_t^2 + v_{12})}{\rho_6} \\[6pt]
\mathcal{N}_{59}^{(p)} &= \epsilon^3 (1-2\epsilon) r_5
\end{align}
}
\masterintegral{171}{\input{diagrams/5PropSectors/kite171}}{\begin{align}
\mathcal{N}_{60}^{(p)} &= \epsilon^4 r_{10} \\[6pt]
\mathcal{N}_{61}^{(p)} &= \frac{\epsilon^3 m_t^2 (2m_t^2 - q^2 + v_{12} - v_{34})}{\rho_2} \\[6pt]
\mathcal{N}_{62}^{(p)} &= \epsilon^3 r_5 \frac{q^2 + v_{34}}{\rho_4} \\[6pt]
\mathcal{N}_{63}^{(p)} &= \frac{\epsilon^3 v_{15} (q^2 + v_{34})}{\rho_6} \\[6pt]
\mathcal{N}_{64}^{(p)} &= \frac{\epsilon^3 v_{15} (2m_t^2 + v_{12})}{\rho_8}
\end{align}
}
\masterintegral{173}{\input{diagrams/5PropSectors/kite173}}{\begin{equation}
\mathcal{N}_{65}^{(p)} = \epsilon^4 (-2m_t^2 + q^2 - v_{12} + v_{34})
\end{equation}
}
\masterintegral{179}{\input{diagrams/5PropSectors/kite179}}{\begin{align}
\mathcal{N}_{66}^{(p)} &= \epsilon^4 (q^2 - v_{15} + v_{23} - v_{45}) \\[6pt]
\mathcal{N}_{67}^{(p)} &= \frac{\epsilon^3 m_t^2 v_{45}}{\rho_2}
\end{align}
}
\masterintegral{181}{\input{diagrams/5PropSectors/kite181}}{\begin{align}
\mathcal{N}_{68}^{(p)} &= \epsilon^4 (v_{34} + v_{45}) \\[6pt]
\mathcal{N}_{69}^{(p)} &= \frac{\epsilon^3 (2m_t^2 + v_{12}) v_{34}}{\rho_3}
\end{align}
}
\masterintegral{182}{\input{diagrams/5PropSectors/kite182}}{\begin{align}
\mathcal{N}_{70}^{(p)} &= \epsilon^4 (q^2 - v_{15} + v_{23} + v_{34}) \\[6pt]
\mathcal{N}_{71}^{(p)} &= \frac{\epsilon^3 m_t^2 v_{34}}{\rho_2}
\end{align}
}
\masterintegral{185}{\input{diagrams/5PropSectors/boxBubble185}}{\begin{equation}
\mathcal{N}_{72}^{(p)} = \epsilon^3 (1-2\epsilon) v_{34}
\end{equation}
}
\masterintegral{186}{\input{diagrams/5PropSectors/boxBubble186}}{\begin{align}
\mathcal{N}_{73}^{(p)} &= \frac{\epsilon^3 \left[ q^2 (q^2 - v_{15} + v_{23}) + (m_t^2 + q^2 + v_{23}) v_{34} \right]}{\rho_2} \\[6pt]
\mathcal{N}_{74}^{(p)} &= \frac{\epsilon^3 \left[ q^2 (q^2 - v_{15} + v_{23}) + (q^2 + v_{23}) v_{34} \right]}{\rho_8} - \frac{\epsilon^3 m_t^2 v_{34}}{\rho_2}
\end{align}
}
\masterintegral{213}{\input{diagrams/5PropSectors/kite213}}{\begin{equation}
\mathcal{N}_{75}^{(p)} = \epsilon^4 r_1
\end{equation}
}
\masterintegral{214}{\input{diagrams/5PropSectors/kite214}}{\begin{align}
\mathcal{N}_{76}^{(p)} &= \epsilon^4 r_{12} \\[6pt]
\mathcal{N}_{77}^{(p)} &= \epsilon^3 r_1 \frac{m_t^2}{\rho_2} \\[6pt]
\mathcal{N}_{78}^{(p)} &= \epsilon^3 r_3 \frac{v_{45}}{\rho_5} \\[6pt]
\mathcal{N}_{79}^{(p)} &= \epsilon^3 r_5 \frac{v_{45}}{\rho_7} \\[6pt]
\mathcal{N}_{80}^{(p)} &= \epsilon^3 r_6 \frac{1}{\rho_8} \\[6pt]
\mathcal{N}_{81}^{(p)} &= \frac{\epsilon^2 m_t^2 q^2 v_{45}}{\rho_2 \rho_5} + \frac{\epsilon^3 m_t^2 (2m_t^2 - q^2 + v_{12} - v_{45})}{\rho_2}  \\ &- \frac{\epsilon^3 v_{23} v_{45}}{\rho_5} - \frac{\epsilon^3 (2m_t^2 + v_{12})(q^2 + v_{23})}{2\rho_8}
\end{align}
}
\masterintegral{218}{\input{diagrams/5PropSectors/boxBubble218}}{\begin{align}
\mathcal{N}_{82}^{(p)} &= \epsilon^3 r_7 \frac{1}{\rho_2} \\[6pt]
\mathcal{N}_{83}^{(p)} &= \epsilon^3 r_6 \left( \frac{1}{\rho_8} + \frac{1}{\rho_2} \right) \\[6pt]
\mathcal{N}_{84}^{(p)} &= \epsilon^3 (1-2\epsilon) r_1 - \epsilon^3 r_1 \frac{m_t^2}{\rho_2}
\end{align}
}
\masterintegral{230}{\input{diagrams/5PropSectors/kite230}}{\begin{align}
\mathcal{N}_{85}^{(p)} &= \epsilon^4 (2m_t^2 - q^2 + v_{12} + v_{15} - v_{34}) \\[6pt]
\mathcal{N}_{86}^{(p)} &= \frac{\epsilon^3 m_t^2 (-2m_t^2 + q^2 - v_{12} + v_{34})}{\rho_2}
\end{align}
}
\masterintegral{234}{\input{diagrams/5PropSectors/boxBubble234}}{\begin{align}
\mathcal{N}_{87}^{(p)} &= \frac{\epsilon^3 \left[ 2m_t^4 + v_{12} v_{15} - m_t^2 (q^2 - v_{12} - 2v_{15} + v_{34}) \right]}{\rho_2} \\[6pt]
\mathcal{N}_{88}^{(p)} &= \frac{\epsilon^3 (2m_t^2 + v_{12}) v_{15}}{\rho_8} - \frac{\epsilon^3 m_t^2 (2m_t^2 - q^2 + v_{12} - v_{34})}{\rho_2}
\end{align}
}
\masterintegral{242}{\input{diagrams/5PropSectors/boxBubble242}}{\begin{align}
\mathcal{N}_{89}^{(p)} &= \frac{\epsilon^3 (m_t^2 + v_{15}) v_{45}}{\rho_2} \\[6pt]
\mathcal{N}_{90}^{(p)} &= \epsilon^3 v_{45} \left( \frac{v_{15}}{\rho_8} - \frac{m_t^2}{\rho_2} \right)
\end{align}
}
\masterintegral{244}{\input{diagrams/5PropSectors/boxBubble244}}{\begin{equation}
\mathcal{N}_{91}^{(p)} = \epsilon^3 (1-2\epsilon) v_{45}
\end{equation}
}

\newpage
\subsection*{6-Propagator Sectors}

\masterintegral{95}{\input{diagrams/6PropSectors/ditriangle95}}{\begin{equation}
\mathcal{N}_{92}^{(p)} = \epsilon^4 r_5 r_1
\end{equation}
}
\masterintegral{125}{\input{diagrams/6PropSectors/diamondBubble125}}{\begin{equation}
\mathcal{N}_{93}^{(p)} = \epsilon^3 (1-2\epsilon) (q^2 + v_{34}) v_{45}
\end{equation}
}
\masterintegral{159}{\input{diagrams/6PropSectors/boxTriangle159}}{\begin{equation}
\mathcal{N}_{94}^{(p)} = \epsilon^4 r_3 (2m_t^2 + v_{12})
\end{equation}
}
\masterintegral{175}{\input{diagrams/6PropSectors/boxTriangle175}}{\begin{equation}
\mathcal{N}_{95}^{(p)} = \epsilon^4 r_4 (2m_t^2 + v_{12})
\end{equation}
}
\masterintegral{183}{\input{diagrams/6PropSectors/boxTriangle183}}{\begin{align}
\mathcal{N}_{96}^{(p)} &= \epsilon^4 r_8 \\[6pt]
\mathcal{N}_{97}^{(p)} &= \epsilon^3 r_9 \frac{\mu_{11}}{\rho_8}
\end{align}
}
\masterintegral{187}{\input{diagrams/6PropSectors/boxTriangle187}}{\begin{align}
\mathcal{N}_{98}^{(p)} &= \epsilon^3 r_9 \frac{\mu_{22}}{\rho_8} \\[6pt]
\mathcal{N}_{99}^{(p)} &= \epsilon^3 r_9 \frac{\mu_{12}}{\rho_8} \\[6pt]
\mathcal{N}_{100}^{(p)} &= \epsilon^4 r_{13} \\[6pt]
\mathcal{N}_{101}^{(p)} &= \frac{\epsilon^3 m_t^2 v_{45} (q^2 + v_{34})}{\rho_2} \\ &- \epsilon^4 \left[ q^4 + v_{34}(v_{23} - v_{45}) + q^2 (-v_{15} + v_{23} + v_{34} - v_{45}) \right] \\[6pt]
\mathcal{N}_{102}^{(p)} &= \frac{\epsilon^3 m_t^2 v_{34} \rho_7}{\rho_2} \\ &- \epsilon^4 \left[ q^4 + v_{34}(v_{23} - v_{45}) + q^2 (-v_{15} + v_{23} + v_{34} - v_{45}) \right]
\end{align}
}
\masterintegral{189}{\input{diagrams/6PropSectors/boxTriangle189}}{\begin{equation}
\mathcal{N}_{103}^{(p)} = \epsilon^4 \left[ -(2m_t^2 + v_{12}) v_{34} + (q^2 + v_{34}) v_{45} \right]
\end{equation}
}
\masterintegral{215}{\input{diagrams/6PropSectors/boxTriangle215}}{\begin{equation}
\mathcal{N}_{104}^{(p)} = \epsilon^4 r_2 (2m_t^2 + v_{12})
\end{equation}
}
\masterintegral{245}{\input{diagrams/6PropSectors/boxTriangle245}}{\begin{equation}
\mathcal{N}_{105}^{(p)} = \epsilon^4 v_{45} (-2m_t^2 + q^2 - v_{12} + v_{34})
\end{equation}
}
\masterintegral{246}{\input{diagrams/6PropSectors/boxTriangle246}}{\begin{align}
\mathcal{N}_{106}^{(p)} &= \epsilon^3 r_9 \frac{\mu_{22}}{\rho_8} \\[6pt]
\mathcal{N}_{107}^{(p)} &= \epsilon^3 r_9 \frac{\mu_{12}}{\rho_8} \\[6pt]
\mathcal{N}_{108}^{(p)} &= \epsilon^4 r_4 v_{45} \\[6pt]
\mathcal{N}_{109}^{(p)} &= \frac{\epsilon^3 m_t^2 v_{45} (q^2 + v_{34})}{\rho_2} + \epsilon^4 (q^2 - v_{15} + v_{34}) v_{45} \\[6pt]
\mathcal{N}_{110}^{(p)} &= \frac{\epsilon^3 m_t^2 v_{45} \rho_4}{\rho_2} + \epsilon^4 (q^2 - v_{15} + v_{34}) v_{45}
\end{align}
}
\vspace{-10mm}
\masterintegralwide{250}{\input{diagrams/6PropSectors/pentaBubble250}}{\begin{align}
\mathcal{N}_{111}^{(p)} &= \epsilon^3 r_9 \frac{\mu_{22}}{\rho_2} \\[6pt]
\mathcal{N}_{112}^{(p)} &= \epsilon^3 r_9 \frac{\mu_{22}}{\rho_8} \\[6pt]
\mathcal{N}_{113}^{(p)} &= \frac{\epsilon^3 (q^2+v_{34})}{D_{250}} \Bigg[ v_{45} \Big( \big(q^2 (q^2-v_{15}+v_{23})+(m_t^2+q^2+v_{23}) v_{34}\big) \\
&\quad \times \big(2 m_t^4+v_{12} v_{15}-m_t^2 (q^2-v_{12}-2 v_{15}+v_{34})\big) - m_t^2 (m_t^2+v_{15}) (q^2+v_{34}) v_{45} \Big) \frac{\rho_9}{\rho_2} \\
&\quad + m_t^2 r_9^2 \mu_{22} \left( \frac{1}{\rho_2} + \frac{1}{2\rho_8} \right) + \frac{m_t^2}{2} \left( P_1 \frac{\rho_7}{\rho_2} - P_2 \frac{\rho_6}{\rho_2} - P_3 \frac{\rho_5}{\rho_2} \right) - \frac{v_{45}}{2} P_4 \frac{\rho_4}{\rho_2} \Bigg]
\end{align}
}
Several basis elements, starting with $\mathcal{N}_{113}^{(p)}$,
involve large polynomials in the external scales $\mathbf{x}$. We
denote these by $D_i$ (denominators) and $P_i$ (numerators); their
explicit expressions are collected in section~\ref{app:polynomials}.

\subsection*{7-Propagator Sectors}

\vspace{-5mm}
\masterintegral{127}{\begin{tikzpicture}[scale=1.50]
        \coordinate (i1) at (0,-.5);
        \coordinate (i2) at (0,0.5);
        \coordinate (i3) at ($(i1)+(30:1)$);
        \coordinate (i4) at ($(i3)+(30:1)$);
        \coordinate (i5) at ($(i4)+(-30:1)$);
        \coordinate (i6) at ($(i3)+(-30:1)$);

        \coordinate (v1) at ($(i1) + (-150:0.75)$);
        \coordinate (v2) at ($(i2) + (150:0.75)$);
        \coordinate (v3) at ($(i4) + (90:0.75)$);
        \coordinate (v4) at ($(i5) + (0:0.75)$);
        \coordinate (v5) at ($(i6) + (-90:0.75)$);

        \draw[top] (i1) -- (i2) node[pos=0.5, left, blue] {\small 2};
        \draw[thick] (i2) -- (i3) node[pos=0.5, above, blue] {\small 3};
        \draw[thick] (i3) -- (i1) node[pos=0.5, below, blue] {\small 1};
        \draw[thick] (i3) -- (i4) node[pos=0.5, above, blue] {\small 4};
        \draw[thick] (i4) -- (i5) node[pos=0.5, above, blue] {\small 5};
        \draw[thick] (i5) -- (i6) node[pos=0.5, below, blue] {\small 6};
        \draw[thick] (i6) -- (i3) node[pos=0.5, below, blue] {\small 7};

        \draw[top] (v1) -- (i1) node[pos=0.0, left, black] {\small 1};
        \draw[top] (v2) -- (i2) node[pos=0.0, left, black] {\small 2};
        \draw[boson] (v3) -- (i4) node[pos=0.0, above, black] {\small 3};
        \draw[thick] (v4) -- (i5) node[pos=0.0, right, black] {\small 4};
        \draw[thick] (v5) -- (i6) node[pos=0.0, below, black] {\small 5};
\end{tikzpicture}}{\begin{equation}
\mathcal{N}_{114}^{(p)} = \epsilon^4 r_5 v_{45} (q^2 + v_{34})
\end{equation}
}
\vspace{-10mm}
\masterintegralwide{191}{\begin{tikzpicture}[scale=1.50]
        \coordinate (i1) at (0,0);
        \coordinate (i2) at (0,1);
        \coordinate (i3) at (2,1);
        \coordinate (i4) at (2,0);
        \coordinate (i5) at (1,1);
        \coordinate (i6) at (1,0);

        \coordinate (v1) at ($(i1) + (-135:0.75)$);
        \coordinate (v2) at ($(i2) + (135:0.75)$);
        \coordinate (v3) at ($(i3) + (45:0.75)$);
        \coordinate (v4) at ($(i4) + (-45:0.75)$);
        \coordinate (v5) at ($(i6) + (-90:0.75)$);

        \draw[top] (i1) -- (i2) node[pos=0.5, left, blue] {\small 2};
        \draw[thick] (i2) -- (i5) node[pos=0.5, above, blue] {\small 3};
        \draw[thick] (i5) -- (i6) node[pos=0.5, left, blue] {\small 8};
        \draw[thick] (i6) -- (i1) node[pos=0.5, below, blue] {\small 1};
        \draw[thick] (i5) -- (i3) node[pos=0.5, above, blue] {\small 4};
        \draw[thick] (i3) -- (i4) node[pos=0.5, right, blue] {\small 5};
        \draw[thick] (i4) -- (i6) node[pos=0.5, below, blue] {\small 6};

        \draw[top] (v1) -- (i1) node[pos=0, left, black] {\small 1};
        \draw[top] (v2) -- (i2) node[pos=0, left, black] {\small 2};
        \draw[boson] (v3) -- (i3) node[pos=0, right, black] {\small 3};
        \draw[thick] (v4) -- (i4) node[pos=0, right, black] {\small 4};
        \draw[thick] (v5) -- (i6) node[pos=0, below, black] {\small 5};
\end{tikzpicture}}{\begin{align}
\mathcal{N}_{115}^{(p)} &= \epsilon^4 r_9 \mu_{12}\ , \ \
\mathcal{N}_{116}^{(p)} = \epsilon^4 (2m_t^2 + v_{12}) \left[ q^2(q^2 - v_{15} + v_{23}) + (q^2 + v_{23}) v_{34} \right] \\[6pt]
\mathcal{N}_{117}^{(p)} &= \epsilon^4 (2m_t^2 + v_{12}) \left[ v_{34} \rho_9 - (q^2 - v_{15} + v_{23} + 2v_{34})\rho_4 \right] \\[6pt]
\mathcal{N}_{118}^{(p)} &= \frac{r_5}{D_{191}} \Bigg[ \epsilon^4 \Big( P_5\, \rho_{10} + q^2 r_9^2\, \mu_{12} - P_6 - \frac{1}{2} P_8\, \rho_3 + \frac{1}{2} q^2 P_9\, \rho_2 \Big) + \frac{\epsilon^3 q^2 r_9^2}{2 \rho_8} \big( \mu_{11} \rho_4 - \mu_{12} \rho_3 \big) \\
&\quad + \frac{\epsilon^2 P_7}{q^2 (q^2-v_{15}+v_{23})+(q^2+v_{23}) v_{34}} \bigg( \frac{(3 m_t^2+2 (q^2+v_{23})) \rho_1 \rho_3 \rho_4 \rho_6}{4 \rho_2 \rho_8} \\
&\quad - \frac{(q^2+v_{23}) \rho_1 \rho_3 \rho_4 \rho_6}{8 \rho_5 \rho_8} - \frac{(3 m_t^2+2 v_{15}) \rho_1 \rho_3 \rho_4 \rho_5}{4 \rho_2 \rho_6} + \frac{v_{15} \rho_1 \rho_3 \rho_4 \rho_5}{8 \rho_6 \rho_8} \\
&\quad - \frac{3}{2} \epsilon^2 (q^2-v_{15}+v_{23}+v_{34}) \rho_1 \rho_4 - \epsilon\, m_t^2 v_{34} \frac{\rho_1 \rho_4}{\rho_2} \\
&\quad + \frac{3 (1-2 \epsilon) (2-3 \epsilon) (1-3 \epsilon)}{4 \epsilon} \left( \frac{\rho_1 \rho_2 \rho_4 \rho_6}{q^2} - \frac{\rho_1 \rho_2 \rho_4 \rho_5}{q^2+v_{34}} \right) \\
&\quad + \frac{\epsilon}{4} \big(q^2 (q^2-v_{15}+v_{23})+(q^2+v_{23}) v_{34}\big) \left( \frac{\rho_1 \rho_3}{\rho_2} + \frac{\rho_1 \rho_3}{\rho_8} \right) \bigg) \Bigg]
\end{align}
}
See section~\ref{app:polynomials} for definitions of the $D_i$ and
$P_i$ polynomials. 

\masterintegralwide{223}{\begin{tikzpicture}[scale=1.50]
        \coordinate (i1) at (0,0);
        \coordinate (i2) at (0,1);
        \coordinate (i3) at (2,1);
        \coordinate (i4) at (2,0);
        \coordinate (i5) at (1,1);
        \coordinate (i6) at (1,0);

        \coordinate (v1) at ($(i1) + (-135:0.75)$);
        \coordinate (v2) at ($(i2) + (135:0.75)$);
        \coordinate (v3) at ($(i3) + (45:0.75)$);
        \coordinate (v4) at ($(i4) + (-30:0.75)$);
        \coordinate (v5) at ($(i4) + (-60:0.75)$);

        \draw[top] (i1) -- (i2) node[pos=0.5, left, blue] {\small 2};
        \draw[thick] (i2) -- (i5) node[pos=0.5, above, blue] {\small 3};
        \draw[thick] (i5) -- (i6) node[pos=0.5, left, blue] {\small 8};
        \draw[thick] (i6) -- (i1) node[pos=0.5, below, blue] {\small 1};
        \draw[thick] (i5) -- (i3) node[pos=0.5, above, blue] {\small 4};
        \draw[thick] (i3) -- (i4) node[pos=0.5, right, blue] {\small 5};
        \draw[thick] (i4) -- (i6) node[pos=0.5, below, blue] {\small 7};

        \draw[top] (v1) -- (i1) node[pos=0, left, black] {\small 1};
        \draw[top] (v2) -- (i2) node[pos=0, left, black] {\small 2};
        \draw[boson] (v3) -- (i3) node[pos=0, right, black] {\small 3};
        \draw[thick] (v4) -- (i4) node[pos=0, right, black] {\small 4};
        \draw[thick] (v5) -- (i4) node[pos=0, right, black] {\small 5};
\end{tikzpicture}}{\begin{align}
\mathcal{N}_{119}^{(p)} &= \epsilon^4 r_6 (2m_t^2 + v_{12}) \\[6pt]
\mathcal{N}_{120}^{(p)} &= \epsilon^4 r_1 (2m_t^2 + v_{12}) (\rho_9 - 2\rho_4) \\[6pt]
\mathcal{N}_{121}^{(p)} &= \epsilon^4 r_5 (2m_t^2 + v_{12}) (\rho_{10} - 2m_t^2 - v_{12} + v_{45}) \nonumber \\
&\quad + \frac{1}{2}\epsilon^3 r_5 \Bigg[ (2m_t^2 + v_{12} - v_{45}) \frac{\rho_3 \rho_7}{\rho_8} - (2m_t^2 + q^2 + v_{12}) \frac{\rho_1 \rho_4}{\rho_8} \\ &+ (q^2 + v_{45}) \left( \frac{\rho_1 \rho_3}{\rho_2} + \frac{\rho_1 \rho_3}{\rho_8} \right) \Bigg] \\[6pt]
\mathcal{N}_{122}^{(p)} &= \epsilon^3 (2 m_t^2 + v_{12}) \Big( q^2\,v_{45}\frac{\rho_9}{\rho_5} + \epsilon (2 m_t^2 + v_{12})(q^2 + v_{23}) + \epsilon (2m_t^2 - q^2 + v_{12} - v_{45})\rho_9 \Big) \\
&\quad + \epsilon^3 (2 m_t^2-q^2+v_{12}-v_{45}) \Big( \frac{\rho_2 \rho_4 \rho_7}{\rho_5} - \frac{\rho_2 \rho_3 \rho_7}{\rho_1} - \frac{\rho_1 \rho_2 \rho_4}{\rho_3} \\
&\quad - (1-2 \epsilon) \rho_2 \rho_8 - \epsilon (\rho_2 \rho_7 + \rho_2 \rho_4) \Big) \\
&\quad - \epsilon^3 (2 m_t^2+v_{12}) \Big( (q^2-v_{23}) \Big( \frac{2 \rho_4 \rho_7}{\rho_5} - \frac{\rho_1 \rho_4}{\rho_8} \Big) + 2 \epsilon (2 m_t^2+q^2+v_{12}-v_{45}) \rho_4 \\
&\quad + (q^2+v_{23}) \Big( \frac{\rho_3 \rho_7}{\rho_8} - \frac{\rho_1 \rho_3}{\rho_2} - \frac{\rho_1 \rho_3}{\rho_8} \Big) \Big)
\end{align}
}
\masterintegralwide{239}{\begin{tikzpicture}[scale=1.50]
        \coordinate (i1) at (0,0);
        \coordinate (i2) at (0,1);
        \coordinate (i3) at (2,1);
        \coordinate (i4) at (2,0);
        \coordinate (i5) at (1,1);
        \coordinate (i6) at (1,0);

        \coordinate (v1) at ($(i1) + (-135:0.75)$);
        \coordinate (v2) at ($(i2) + (135:0.75)$);
        \coordinate (v3) at ($(i3) + (60:0.75)$);
        \coordinate (v4) at ($(i3) + (30:0.75)$);
        \coordinate (v5) at ($(i4) + (-45:0.75)$);

        \draw[top] (i1) -- (i2) node[pos=0.5, left, blue] {\small 2};
        \draw[thick] (i2) -- (i5) node[pos=0.5, above, blue] {\small 3};
        \draw[thick] (i5) -- (i6) node[pos=0.5, left, blue] {\small 8};
        \draw[thick] (i6) -- (i1) node[pos=0.5, below, blue] {\small 1};
        \draw[thick] (i5) -- (i3) node[pos=0.5, above, blue] {\small 4};
        \draw[thick] (i3) -- (i4) node[pos=0.5, right, blue] {\small 6};
        \draw[thick] (i4) -- (i6) node[pos=0.5, below, blue] {\small 7};

        \draw[top] (v1) -- (i1) node[pos=0, left, black] {\small 1};
        \draw[top] (v2) -- (i2) node[pos=0, left, black] {\small 2};
        \draw[boson] (v3) -- (i3) node[pos=0, right, black] {\small 3};
        \draw[thick] (v4) -- (i3) node[pos=0, right, black] {\small 4};
        \draw[thick] (v5) -- (i4) node[pos=0, right, black] {\small 5};
\end{tikzpicture}}{\begin{align}
\mathcal{N}_{123}^{(p)} &= \epsilon^4 (2m_t^2 + v_{12})^2 v_{15} \\[6pt]
\mathcal{N}_{124}^{(p)} &= \epsilon^4 (2m_t^2 + v_{12})(2m_t^2 - q^2 + v_{12} - v_{34})\rho_9 \\
&\quad + (2m_t^2 - q^2 + v_{12} - v_{34}) \Bigg[ \frac{3 \epsilon (1-2 \epsilon) (2-3 \epsilon) (1-3 \epsilon)}{v_{15}} \left( \frac{\epsilon\, \rho_1 \rho_3 \rho_6 \rho_7}{4 (1-4 \epsilon) m_t^2} - \frac{\rho_2 \rho_3 \rho_6 \rho_7}{2 m_t^2+v_{12}} \right. \\
&\quad \left. + \frac{\rho_1 \rho_2 \rho_4 \rho_7}{q^2+v_{34}} \right) + \epsilon^2 \left( \frac{(3 m_t^2+2 v_{15}) \rho_1 \rho_3 \rho_4 \rho_7}{v_{15} \rho_2 \rho_6} - \frac{\rho_1 \rho_3 \rho_4 \rho_7}{2 \rho_6 \rho_8} \right) + 2 \epsilon^3 (2 m_t^2+v_{12}) \frac{\rho_4 \rho_7}{\rho_6} \\
&\quad - \frac{\epsilon^3}{v_{15}} \left( 4 m_t^2 (2 m_t^2-q^2+v_{12}-v_{34}) \frac{\rho_1 \rho_4}{\rho_2} + 6 \epsilon (2 m_t^2-q^2+v_{12}+v_{15}-v_{34}) \rho_1 \rho_4 \right) \Bigg] \\[6pt]
\mathcal{N}_{125}^{(p)} &= r_5 \Bigg[ \epsilon^4 (2m_t^2 + v_{12}) \left(\rho_{11} - (2m_t^2 + q^2 + v_{12} + v_{34}) \right) + \frac{\epsilon^3}{2} (2 m_t^2+v_{12}) \frac{\rho_3 \rho_7}{\rho_8} \\
&\quad + \frac{\epsilon^3}{2} (q^2+v_{34}) \left( \frac{\rho_1 \rho_3}{\rho_2} + \frac{\rho_1 \rho_3}{\rho_8} \right) + \frac{2 m_t^2+q^2+v_{12}+v_{34}}{v_{15} (2 m_t^2+v_{12})} \bigg( 3 \epsilon (1-3 \epsilon) (2-3 \epsilon) (1-2 \epsilon) \\
&\quad \times \left( \frac{\epsilon\, \rho_1 \rho_3 \rho_6 \rho_7}{8 (1-4 \epsilon) m_t^2} - \frac{\rho_2 \rho_3 \rho_6 \rho_7}{2 (2 m_t^2+v_{12})} + \frac{\rho_1 \rho_2 \rho_4 \rho_7}{2 (q^2+v_{34})} \right) \\
&\quad + \epsilon^2 \left( \frac{(3 m_t^2+2 v_{15}) \rho_1 \rho_3 \rho_4 \rho_7}{2 \rho_2 \rho_6} - \frac{v_{15} \rho_1 \rho_3 \rho_4 \rho_7}{4 \rho_6 \rho_8} \right) \\
&\quad - 3 \epsilon^4 (2 m_t^2-q^2+v_{12}+v_{15}-v_{34}) \rho_1 \rho_4 - 2 \epsilon^3 m_t^2 (2 m_t^2-q^2+v_{12}-v_{34}) \frac{\rho_1 \rho_4}{\rho_2} \bigg) \Bigg]
\end{align}
}
\vspace{-10mm}
\masterintegralwide{247}{\begin{tikzpicture}[scale=1.50]
        \coordinate (i1) at (0,0);
        \coordinate (i2) at (0,1);
        \coordinate (i3) at (2,1);
        \coordinate (i4) at (2,0);
        \coordinate (i5) at (1,1);
        \coordinate (i6) at (1,0);

        \coordinate (v1) at ($(i1) + (-135:0.75)$);
        \coordinate (v2) at ($(i2) + (135:0.75)$);
        \coordinate (v3) at ($(i5) + (90:0.75)$);
        \coordinate (v4) at ($(i3) + (45:0.75)$);
        \coordinate (v5) at ($(i4) + (-45:0.75)$);

        \draw[top] (i1) -- (i2) node[pos=0.5, left, blue] {\small 2};
        \draw[thick] (i2) -- (i5) node[pos=0.5, above, blue] {\small 3};
        \draw[thick] (i5) -- (i6) node[pos=0.5, left, blue] {\small 8};
        \draw[thick] (i6) -- (i1) node[pos=0.5, below, blue] {\small 1};
        \draw[thick] (i5) -- (i3) node[pos=0.5, above, blue] {\small 5};
        \draw[thick] (i3) -- (i4) node[pos=0.5, right, blue] {\small 6};
        \draw[thick] (i4) -- (i6) node[pos=0.5, below, blue] {\small 7};

        \draw[top] (v1) -- (i1) node[pos=0, left, black] {\small 1};
        \draw[top] (v2) -- (i2) node[pos=0, left, black] {\small 2};
        \draw[boson] (v3) -- (i5) node[pos=0, above, black] {\small 3};
        \draw[thick] (v4) -- (i3) node[pos=0, right, black] {\small 4};
        \draw[thick] (v5) -- (i4) node[pos=0, right, black] {\small 5};
\end{tikzpicture}}{\begin{align}
\mathcal{N}_{126}^{(p)} &= \epsilon^4 r_9 \mu_{12} \\[6pt]
\mathcal{N}_{127}^{(p)} &= \epsilon^4 (2m_t^2 + v_{12}) v_{15} v_{45} \\[6pt]
\mathcal{N}_{128}^{(p)} &= r_5 \Bigg[ \epsilon^4 v_{45} \Big(\rho_{11} - (2m_t^2 + q^2 + v_{12} + v_{34}) - \rho_1 \Big) - \frac{\epsilon^3}{2} v_{45} \left( \frac{\rho_1 \rho_3}{\rho_2} + \frac{\rho_1 \rho_3}{\rho_8} \right) \\
&\quad + \frac{\epsilon^3}{v_{15}} \left( 2 m_t^2 v_{45} \frac{\rho_3 \rho_7}{\rho_2} - 3 \epsilon (q^2-v_{15}+v_{23}-v_{45}) \rho_3 \rho_7 \right) \\
&\quad + \frac{3 \epsilon (1-3 \epsilon) (2-3 \epsilon) (1-2 \epsilon)}{2 v_{15} v_{45}} \rho_2 \rho_3 \rho_6 \rho_7 + \epsilon^2 \left( \frac{\rho_1 \rho_3 \rho_5 \rho_7}{4 \rho_6 \rho_8} - \frac{(3 m_t^2+2 v_{15}) \rho_1 \rho_3 \rho_5 \rho_7}{2 v_{15} \rho_2 \rho_6} \right) \\
&\quad + \frac{\epsilon^2}{v_{15}} \left( \frac{(3 m_t^2+2 (q^2+v_{23})) \rho_1 \rho_3 \rho_6 \rho_7}{2 \rho_2 \rho_8} - \frac{(q^2+v_{23}) \rho_1 \rho_3 \rho_6 \rho_7}{4 \rho_5 \rho_8} \right) \Bigg] \\[6pt]
\mathcal{N}_{129}^{(p)} &= \frac{1}{D_{247}} \Bigg[ \epsilon^4 (2 m_t^2+v_{12}) \big(v_{15} (q^2-v_{15}+v_{23})-(m_t^2+v_{15}) v_{45}\big) \\
&\quad \times \Big( v_{45} \rho_4 - v_{45} (q^2+v_{34}) + v_{34} \rho_7 \Big) \\
&\quad - \epsilon^4 r_9^2 \mu_{12} - \frac{1}{2} \epsilon^4 (2 m_t^2+v_{12}) P_{11}\, \rho_6 \\
&\quad + \frac{\epsilon^3 r_9^2}{\rho_8} \left( \frac{1}{4} \mu_{11} \rho_7 - \frac{1}{2} \mu_{22} \rho_1 \right) \\
&\quad + \frac{P_{10}}{v_{15}} \bigg( \frac{3}{2} \epsilon (1-3 \epsilon) (2-3 \epsilon) (1-2 \epsilon) \left( \frac{\rho_2 \rho_3 \rho_5 \rho_6 \rho_7}{(2 m_t^2+v_{12}) \rho_4} - \frac{\rho_1 \rho_2 \rho_5 \rho_7}{q^2+v_{34}} - \frac{\epsilon\, \rho_1 \rho_3 \rho_5 \rho_6 \rho_7}{4 (1-4 \epsilon) m_t^2 \rho_4} \right) \\
&\quad - \epsilon^2 (m_t^2+v_{15}) \frac{\rho_1 \rho_3 \rho_5 \rho_7}{\rho_2 \rho_6} - \frac{\epsilon^2}{4} \left( 2 m_t^2 \frac{\rho_1 \rho_3 \rho_5 \rho_7}{\rho_2 \rho_6} - v_{15} \frac{\rho_1 \rho_3 \rho_5 \rho_7}{\rho_6 \rho_8} \right) \\
&\quad - \epsilon^3 (2 m_t^2+v_{12}) v_{15} \frac{\rho_5 \rho_7}{\rho_6} + 3 \epsilon^4 (2 m_t^2-q^2+v_{12}+v_{15}-v_{34}) \rho_1 \rho_5 \\
&\quad + 2 \epsilon^3 m_t^2 (2 m_t^2-q^2+v_{12}-v_{34}) \frac{\rho_1 \rho_5}{\rho_2} \bigg) \Bigg]
\end{align}
}
See section~\ref{app:polynomials} for definitions of the $D_i$ and
$P_i$ polynomials.

\newpage
\subsection*{8-Propagator Sector}

\masterintegral{255}{\begin{tikzpicture}[scale=1.50]
        \coordinate (i1) at (0,0);
        \coordinate (i2) at (0,1);
        \coordinate (i6) at (1,1);
        \coordinate (i7) at (1,0);
        \coordinate (i3) at ($(i6)+(18:1)$);
        \coordinate (i4) at ($(i3)+(-54:1)$);
        \coordinate (i5) at ($(i7)+(-18:1)$);

        \coordinate (v1) at ($(i1) + (-135:0.75)$);
        \coordinate (v2) at ($(i2) + (135:0.75)$);
        \coordinate (v3) at ($(i3) + (72:0.75)$);
        \coordinate (v4) at ($(i4) + (0:0.75)$);
        \coordinate (v5) at ($(i5) + (-72:0.75)$);

        \draw[top] (i1) -- (i2) node[pos=0.5, left, blue] {\small 2};
        \draw[thick] (i2) -- (i6) node[pos=0.5, above, blue] {\small 3}; 
        \draw[thick] (i6) -- (i7) node[pos=0.5, left, blue] {\small 8};
        \draw[thick] (i7) -- (i1) node[pos=0.5, below, blue] {\small 1};
        \draw[thick] (i6) -- (i3) node[pos=0.5, above, blue] {\small 4};
        \draw[thick] (i3) -- (i4) node[pos=0.5, above, blue] {\small 5};
        \draw[thick] (i4) -- (i5) node[pos=0.5, right, blue] {\small 6};
        \draw[thick] (i5) -- (i7) node[pos=0.5, below, blue] {\small 7};

        \draw[top] (v1) -- (i1) node[pos=0, left, black] {\small 1};
        \draw[top] (v2) -- (i2) node[pos=0, left, black] {\small 2};
        \draw[boson] (v3) -- (i3) node[pos=0, above, black] {\small 3};
        \draw[thick] (v4) -- (i4) node[pos=0, right, black] {\small 4};
        \draw[thick] (v5) -- (i5) node[pos=0, below, black] {\small 5};
\end{tikzpicture}}{\begin{align}
\mathcal{N}_{130}^{(p)} &= \epsilon^4 r_5 r_9 \left[ \frac{1-2\epsilon}{1+2\epsilon} \frac{\mu_{12}^2 - \mu_{11}\mu_{22}}{2m_t^2 + v_{12}} + \frac{1}{4}(\mu_{22} - \mu_{12}) \right] \nonumber \\[6pt]
&\quad + \frac{\epsilon^3 r_5 r_9 \mu_{22}}{4(2m_t^2 + v_{12})} \left( \frac{\rho_1 \rho_3}{\rho_2} + \frac{\rho_1 \rho_3}{\rho_8} - \frac{1}{2}\left(\frac{\rho_3\rho_7}{\rho_8} + \frac{\rho_1\rho_4}{\rho_8}\right)\right) \nonumber \\[6pt]
&\quad + \frac{\epsilon^4 r_5 r_9 \mu_{12}}{4(2m_t^2 + v_{12})} (\rho_7 + \rho_4) \\[6pt]
\mathcal{N}_{131}^{(p)} &= \epsilon^4 r_9 (2m_t^2 + v_{12}) \mu_{22} \\[6pt]
\mathcal{N}_{132}^{(p)} &= \epsilon^4 r_9 (2m_t^2 + v_{12}) \mu_{12} \\[6pt]
\mathcal{N}_{133}^{(p)} &= \epsilon^4 v_{45} (q^2 + v_{34}) (2m_t^2 + v_{12}) (\rho_9 - 2\rho_4)
\end{align}
}

\subsection{Polynomials Appearing in Master Integrals}
\label{app:polynomials}

The polynomials $D_i$ and $P_i$ appearing in $\mathcal{N}_{113}^{(p)}$, $\mathcal{N}_{118}^{(p)}$ and $\mathcal{N}_{129}^{(p)}$ are
{\small
\begin{align*}
D_{250} &= 2 v_{12} v_{15} (q^2 (q^2-v_{15}+v_{23})+(q^2+v_{23}) v_{34}) \\
&\quad +2 m_t^{4} (q^2 (q^2-v_{15}+v_{23})+(q^2+v_{15}+v_{23}) v_{34}) \\
&\quad -m_t^2 (q^{6}+q^{4} (-v_{12}-5 v_{15}+v_{23}+2 v_{34}+v_{45}) \\
&\quad +v_{34} (-v_{12} (v_{15}+v_{23})+v_{15} (-4 v_{23}+v_{45})+v_{34} (v_{23}+v_{45})) \\
&\quad +q^2 (4 v_{15}^2+v_{12} (v_{15}-v_{23}-v_{34})+v_{15} (-4 v_{23}-5 v_{34}+v_{45}) \\
&\quad +v_{34} (2 v_{23}+v_{34}+2 v_{45}))) \\[6pt]
P_1 &= 2 m_t^{4} (q^2-v_{15}+v_{23}) v_{34}-(q^2 (q^2-v_{15}+v_{23})+(q^2+v_{23}) v_{34}) (q^{4} \\
&\quad +v_{12} (v_{15}-v_{23})+v_{23} v_{34}+v_{15} v_{45}-v_{34} v_{45} \\
&\quad -q^2 (v_{12}+v_{15}-v_{23}-v_{34}+v_{45}))+m_t^2 (2 q^{6} \\
&\quad +q^{4} (-4 v_{15}+4 v_{23}+v_{34}-2 v_{45})+v_{34} (v_{12} (-v_{15}+v_{23}) \\
&\quad -v_{23} (2 v_{15}-2 v_{23}+v_{34})+(v_{15}-2 v_{23}+v_{34}) v_{45}) \\
&\quad +q^2 (2 v_{15}^2+2 v_{23}^2+v_{12} v_{34}-v_{15} (4 v_{23}+v_{34}-2 v_{45}) \\
&\quad +v_{23} (3 v_{34}-2 v_{45})-v_{34} (v_{34}+v_{45}))) \\[6pt]
P_2 &= (2 m_t^{4}+v_{12} (q^2+v_{23})+m_t^2 (q^2+v_{12}+2 v_{23})) ((2 m_t^2-q^2+v_{12}) (q^2 \\
&\quad -v_{15}+v_{23})-(q^2+v_{23}) v_{34})+(2 m_t^{4} (-2 q^2+2 v_{15}-v_{23}+v_{34}) \\
&\quad +v_{12} (q^{4}+v_{23} (v_{15}+v_{34})+q^2 (-v_{15}+v_{23}+v_{34})) \\
&\quad +m_t^2 (2 q^{4}+2 v_{12} v_{15}-v_{12} v_{23}+2 v_{15} v_{23}+(v_{12}+v_{23}) v_{34} \\
&\quad +q^2 (-2 v_{12}+v_{23}+2 v_{34}))) v_{45}-m_t^2 (q^2+v_{15}+v_{34}) v_{45}^2 \\[6pt]
P_3 &= -4 m_t^{6} (q^2-v_{15}+v_{23})+m_t^2 (-((q^{4}-2 q^2 (v_{12}+v_{15}) \\
&\quad +v_{12} (v_{12}+4 v_{15})) (q^2-v_{15}+v_{23}))+(-2 q^{4}-v_{12} v_{15} \\
&\quad +q^2 (2 v_{12}+3 v_{15}-2 v_{23})+2 (v_{12}+v_{15}) v_{23}) v_{34}-(q^2+v_{23}) v_{34}^2 \\
&\quad -(q^{4}+v_{15} (v_{12}+2 v_{15})-q^2 (v_{12}+v_{15}-2 v_{34})-(v_{12}+v_{15}) v_{34} \\
&\quad +v_{34}^2) v_{45})+v_{12} v_{15} (q^{4}+v_{12} (v_{15}-v_{23})-v_{15} v_{45} \\
&\quad +v_{34} (v_{23}+v_{45})+q^2 (-v_{12}-v_{15}+v_{23}+v_{34}+v_{45})) \\
&\quad +2 m_t^{4} (2 q^{4}+2 v_{15}^2+2 v_{12} (v_{15}-v_{23})-2 v_{15} v_{23}-v_{15} v_{34} \\
&\quad +2 v_{23} v_{34}-v_{15} v_{45}+v_{34} v_{45}+q^2 (-2 v_{12}-4 v_{15}+2 (v_{23}+v_{34}) \\
&\quad +v_{45})) \\[6pt]
P_4 &= 2 m_t^{6} (q^2-v_{15}+v_{23}+4 v_{34})+4 v_{12} v_{15} (q^2 (q^2-v_{15}+v_{23}) \\
&\quad +(q^2+v_{23}) v_{34})+m_t^2 (-4 q^{6}+v_{12} v_{15} (-v_{15}+v_{23}) \\
&\quad +4 v_{12} (v_{15}+v_{23}) v_{34}+v_{23} (9 v_{15}-4 v_{34}) v_{34} \\
&\quad +q^{4} (4 v_{12}+13 v_{15}-4 (v_{23}+2 v_{34}))+q^2 (-3 v_{12} v_{15}-9 v_{15}^2 \\
&\quad +4 v_{12} (v_{23}+v_{34})-4 v_{34} (2 v_{23}+v_{34})+v_{15} (9 v_{23}+13 v_{34}-5 v_{45})) \\
&\quad +v_{15} (v_{15}-5 v_{34}) v_{45})+m_t^{4} (7 q^{4}-2 v_{15}^2+2 v_{15} v_{23} \\
&\quad +10 v_{15} v_{34}+7 v_{23} v_{34}-4 v_{34}^2+v_{12} (-v_{15}+v_{23}+4 v_{34}) \\
&\quad +q^2 (v_{12}-5 v_{15}+7 v_{23}+3 v_{34}-5 v_{45})+v_{15} v_{45}-5 v_{34} v_{45}) \\[6pt]
D_{191} &= 8 m_t^{6} v_{34}+4 m_t^{4} (q^{4}+2 v_{34} (v_{12}+v_{23}-v_{45}) \\
&\quad +q^2 (-v_{15}+v_{23}+v_{34}-v_{45}))+2 m_t^2 (q^{6} \\
&\quad +q^{4} (2 v_{12}-v_{15}+3 v_{23}+v_{34}-2 v_{45})+v_{34} (v_{12}^2+4 v_{12} v_{23} \\
&\quad +2 v_{23}^2-2 (v_{12}+v_{23}) v_{45}+v_{45}^2)+q^2 ((v_{12}+v_{23}) (-2 v_{15}+2 v_{23} \\
&\quad +3 v_{34})-(v_{12}-v_{15}+2 (v_{23}+v_{34})) v_{45}+v_{45}^2)) \\
&\quad +v_{12} (q^{6}+2 v_{23} v_{34} (v_{12}+v_{23}-v_{45}) \\
&\quad +q^{4} (v_{12}-v_{15}+3 v_{23}+v_{34}-v_{45})+q^2 (v_{12} (-v_{15}+v_{23}+2 v_{34}) \\
&\quad +v_{23} (2 v_{23}+3 v_{34})-(2 v_{23}+v_{34}) v_{45}+v_{15} (-2 v_{23}+v_{45}))) \\[6pt]
P_5 &= 4 m_t^{6} v_{34}^2+4 m_t^{4} v_{34} (q^{4}+v_{34} (v_{12}+v_{23}-v_{45}) \\
&\quad +q^2 (-v_{15}+v_{23}+v_{34}-v_{45}))+v_{12} (q^2 (q^2-v_{15}+v_{23}) \\
&\quad +(q^2+v_{23}) v_{34}) (q^{4}+v_{34} (v_{12}+v_{23}-v_{45}) \\
&\quad +q^2 (-v_{15}+v_{23}+v_{34}-v_{45}))+m_t^2 (2 q^{8} \\
&\quad -2 q^{6} (2 v_{15}-2 (v_{23}+v_{34})+v_{45})+v_{34}^2 (v_{12}^2+4 v_{12} v_{23}+2 v_{23}^2 \\
&\quad -2 (v_{12}+v_{23}) v_{45}+v_{45}^2)+q^{4} (2 ((v_{15}-v_{23})^2 \\
&\quad +2 (v_{12}-v_{15}+2 v_{23}) v_{34}+v_{34}^2)+2 (v_{15}-v_{23}-2 v_{34}) v_{45}+v_{45}^2) \\
&\quad +2 q^2 v_{34} (2 (v_{12}+v_{23}) (-v_{15}+v_{23}+v_{34}) \\
&\quad -(v_{12}-v_{15}+2 v_{23}+v_{34}) v_{45}+v_{45}^2)) \\[6pt]
P_6 &= 8 m_t^{8} v_{34}^2+4 m_t^{6} v_{34} (2 q^{4}+v_{34} (3 v_{12}+2 v_{23}-3 v_{45}) \\
&\quad -2 q^2 (v_{15}-v_{23}-v_{34}+v_{45}))+\frac{1}{2} v_{12} (q^{4}+v_{23} v_{34} \\
&\quad +q^2 (-v_{15}+v_{23}+v_{34})) (q^{6}+q^{4} (v_{12}-v_{15}+v_{23}+v_{34}-3 v_{45}) \\
&\quad +2 v_{34} (v_{12}-v_{45}) (v_{12}+v_{23}-v_{45})+q^2 (v_{23} (v_{34}-2 v_{45}) \\
&\quad +v_{12} (-v_{15}+v_{23}+2 v_{34}-2 v_{45})+v_{45} (v_{15}-3 v_{34}+2 v_{45}))) \\
&\quad +2 m_t^{4} (q^{8}+q^{6} (-2 v_{15}+2 v_{23}+3 v_{34}-2 v_{45}) \\
&\quad +v_{34}^2 (3 v_{12}^2+2 v_{23}^2+6 v_{12} (v_{23}-v_{45})-4 v_{23} v_{45}+3 v_{45}^2) \\
&\quad +q^2 v_{34} (-3 v_{15} v_{23}+3 v_{23}^2+4 v_{23} v_{34} \\
&\quad +v_{12} (-6 v_{15}+6 v_{23}+6 v_{34}-4 v_{45})+4 v_{15} v_{45}-6 v_{23} v_{45} \\
&\quad -5 v_{34} v_{45}+4 v_{45}^2)+q^{4} (v_{15}^2+v_{23}^2+6 v_{12} v_{34}+6 v_{23} v_{34} \\
&\quad +2 v_{34}^2-2 v_{23} v_{45}-7 v_{34} v_{45}+v_{45}^2+v_{15} (-2 v_{23}-3 v_{34}+2 v_{45}))) \\
&\quad +m_t^2 (q^{10}+q^{8} (2 v_{12}-2 v_{15}+2 v_{23}+2 v_{34}-3 v_{45}) \\
&\quad +q^{6} (v_{15}^2+v_{23}^2+4 v_{23} v_{34}+v_{34}^2+v_{12} (-4 v_{15}+4 v_{23}+6 v_{34} \\
&\quad -4 v_{45})-2 v_{15} (v_{23}+v_{34}-2 v_{45})-5 v_{23} v_{45}-6 v_{34} v_{45}+3 v_{45}^2) \\
&\quad +v_{34}^2 (v_{12}^3+v_{12}^2 (6 v_{23}-3 v_{45})-v_{45} (2 v_{23}^2-2 v_{23} v_{45} \\
&\quad +v_{45}^2)+v_{12} (4 v_{23}^2-8 v_{23} v_{45}+3 v_{45}^2)) \\
&\quad +q^2 v_{34} (v_{23}^2 (v_{34}-4 v_{45})+(-2 v_{15}+3 v_{34}-2 v_{45}) v_{45}^2 \\
&\quad -2 v_{12}^2 (3 v_{15}-3 v_{23}-3 v_{34}+v_{45})+v_{23} v_{45} (3 v_{15}-5 v_{34}+4 v_{45}) \\
&\quad +v_{12} (-6 v_{15} v_{23}+6 v_{23}^2+8 v_{23} v_{34}+8 v_{15} v_{45}-12 v_{23} v_{45} \\
&\quad -9 v_{34} v_{45}+4 v_{45}^2))+q^{4} (6 v_{12}^2 v_{34}+2 v_{23}^2 v_{34}+2 v_{23} v_{34}^2 \\
&\quad -v_{15}^2 v_{45}-2 v_{23}^2 v_{45}-10 v_{23} v_{34} v_{45}-3 v_{34}^2 v_{45} \\
&\quad +2 v_{23} v_{45}^2+6 v_{34} v_{45}^2-v_{45}^3+v_{15} (-2 v_{23} v_{34}+3 v_{23} v_{45} \\
&\quad +4 v_{34} v_{45}-2 v_{45}^2)+v_{12} (2 v_{15}^2+2 v_{23}^2+12 v_{23} v_{34}+4 v_{34}^2 \\
&\quad -4 v_{23} v_{45}-13 v_{34} v_{45}+v_{45}^2+v_{15} (-4 v_{23}-6 v_{34}+4 v_{45})))) \\[6pt]
P_7 &= 8 m_t^{6} v_{34}^2+4 m_t^{4} v_{34} (2 q^{4}+q^2 (-2 v_{15}+2 v_{23}+3 v_{34}-2 v_{45}) \\
&\quad +2 v_{34} (v_{12}+v_{23}-v_{45}))+(q^2 (q^2-v_{15}+v_{23})+(q^2+v_{23}) v_{34}) (q^{6} \\
&\quad +2 v_{12} v_{34} (v_{12}+v_{23}-v_{45})+q^{4} (3 v_{12}-v_{15}+v_{23}+v_{34}-v_{45}) \\
&\quad +q^2 (v_{23} v_{34}+v_{12} (-3 v_{15}+3 v_{23}+4 v_{34}-2 v_{45})+v_{15} v_{45} \\
&\quad -v_{34} v_{45}))+2 m_t^2 (3 q^{8}+q^{6} (-6 v_{15}+6 v_{23}+7 v_{34}-2 v_{45}) \\
&\quad +v_{34}^2 (v_{12}^2+4 v_{12} v_{23}+2 v_{23}^2-2 (v_{12}+v_{23}) v_{45}+v_{45}^2) \\
&\quad +q^2 v_{34} (-5 v_{15} v_{23}+5 v_{23}^2+6 v_{23} v_{34} \\
&\quad +v_{12} (-4 v_{15}+4 v_{23}+5 v_{34}-2 v_{45})+2 v_{15} v_{45}-4 v_{23} v_{45} \\
&\quad -3 v_{34} v_{45}+2 v_{45}^2)+q^{4} (3 v_{15}^2+3 v_{23}^2+4 v_{34} (v_{12}+v_{34}) \\
&\quad +2 v_{23} (6 v_{34}-v_{45})-5 v_{34} v_{45}+v_{45}^2+v_{15} (-6 v_{23}-7 v_{34}+2 v_{45}))) \\[6pt]
P_8 &= -q^{10}-8 m_t^{6} v_{34}^2-2 v_{12} v_{23} v_{34}^2 (v_{12}+v_{23}-v_{45}) \\
&\quad +4 m_t^{4} v_{34} (-2 q^2 (q^2-v_{15}+v_{23})-2 (q^2+v_{12}+v_{23}) v_{34} \\
&\quad +(q^2+2 v_{34}) v_{45})-q^{6} (v_{15}^2+v_{23}^2+4 v_{23} v_{34}+v_{34}^2 \\
&\quad -2 v_{15} (v_{23}+v_{34})+3 v_{15} v_{45}-2 (v_{23}+2 v_{34}) v_{45}+v_{45}^2 \\
&\quad -v_{12} (2 v_{15}-2 v_{23}-3 v_{34}+v_{45}))-q^{8} (v_{12}-2 (v_{15}-v_{23}-v_{34}+v_{45})) \\
&\quad -q^2 v_{34} (2 v_{12}^2 (-v_{15}+v_{23}+v_{34})+(v_{23}-v_{45}) (v_{23} v_{34} \\
&\quad +(v_{15}-v_{34}) v_{45})+v_{12} (3 v_{23}^2+4 v_{23} v_{34}-3 v_{23} v_{45}-2 v_{34} v_{45} \\
&\quad +3 v_{15} (-v_{23}+v_{45})))-q^{4} (2 v_{12}^2 v_{34} \\
&\quad -(v_{15}-v_{23}-v_{34}+v_{45}) (2 v_{23} v_{34}+(v_{15}-2 v_{34}) v_{45}) \\
&\quad +v_{12} (v_{15}^2+v_{23}^2+6 v_{23} v_{34}+2 v_{34}^2-(v_{23}+3 v_{34}) v_{45} \\
&\quad +v_{15} (-2 v_{23}-3 v_{34}+v_{45})))-2 m_t^2 (q^{8} \\
&\quad -q^{6} (2 v_{15}-2 v_{23}-3 v_{34}+v_{45})+v_{34}^2 (v_{12}^2+4 v_{12} v_{23}+2 v_{23}^2 \\
&\quad -2 (v_{12}+v_{23}) v_{45}+v_{45}^2)+q^{4} (v_{15}^2+v_{23}^2+4 v_{12} v_{34}+6 v_{23} v_{34} \\
&\quad +2 v_{34}^2-(v_{23}+5 v_{34}) v_{45}+v_{15} (-2 v_{23}-3 v_{34}+v_{45})) \\
&\quad +q^2 v_{34} (-3 v_{15} v_{23}+3 v_{23}^2+4 v_{23} v_{34}+3 v_{15} v_{45}-3 v_{23} v_{45} \\
&\quad -4 v_{34} v_{45}+v_{45}^2-v_{12} (4 v_{15}-4 (v_{23}+v_{34})+v_{45}))) \\[6pt]
P_9 &= (2 m_t^2+v_{12}) v_{34} (-((2 m_t^2-q^2+v_{12}) (q^2-v_{15}+v_{23}))+(q^2+v_{23}) v_{34}) \\
&\quad +(q^2 (2 m_t^2+q^2+v_{12}) (q^2-v_{15}+v_{23})+(4 m_t^2 q^2+2 q^{4}+2 q^2 v_{12} \\
&\quad -4 m_t^2 v_{15}-q^2 v_{15}-2 v_{12} v_{15}+(2 (m_t^2+q^2)+v_{12}) v_{23}) v_{34} \\
&\quad +(2 m_t^2+q^2+v_{12}+v_{23}) v_{34}^2) v_{45}-(q^2+v_{34}) (q^2-v_{15}+v_{34}) v_{45}^2 \\[6pt]
D_{247} &= -q^{4}-v_{12} v_{15}+v_{12} v_{23}+2 m_t^2 (q^2-v_{15}+v_{23})+2 v_{15} v_{34}-v_{23} v_{34} \\
&\quad +(v_{15}+v_{34}) v_{45}+q^2 (v_{12}+v_{15}-v_{23}-v_{34}+v_{45}) \\[6pt]
P_{10} &= (2 m_t^2+v_{12}) v_{15} v_{45}+m_t^2 (2 m_t^2-q^2+v_{12}-v_{34}) v_{45} \\
&\quad +v_{15}^2 (v_{34}+v_{45}) \\[6pt]
P_{11} &= (q^2+v_{23}) ((-2 m_t^2+q^2-v_{12}) (q^2-v_{15}+v_{23})+(q^2+v_{23}) v_{34}) \\
&\quad +(4 m_t^{4}-2 q^{4}+q^2 v_{12}+2 q^2 v_{15}+v_{12} v_{15}-2 q^2 v_{23}+v_{12} v_{23} \\
&\quad +v_{15} v_{23}+2 m_t^2 (v_{12}+v_{15}+v_{23}-2 v_{34})-2 (q^2+v_{23}) v_{34}) v_{45} \\
&\quad +(-2 m_t^2+q^2-v_{15}+v_{34}) v_{45}^2
\end{align*}

}

\bibliography{ttZints}

\end{document}